\documentclass[notitlepage,a4paper,aps,prd,onecolumn,superscriptaddress,nofootinbib,groupedaddress,longbibliography]{revtex4-2}
\usepackage{amsmath}
\usepackage{amsfonts}
\usepackage{amssymb}
\usepackage{accents}
\usepackage[utf8]{inputenc}
\usepackage[T1]{fontenc}
\usepackage{graphicx}
\usepackage{mathrsfs}
\usepackage[svgnames]{xcolor}
\usepackage[colorlinks=true]{hyperref}
\usepackage{placeins}
\usepackage{makecell}
\usepackage{array}
\usepackage{adjustbox}

\newcommand{\dd}{\mathrm{d}}

\begin{document}

\title{Dynamical systems approach of Type 1 Newer General Relativity with matter}

\author{Manuel Hohmann}
\email{manuel.hohmann@uol.de}
\author{Vasiliki Karanasou}
\email{vasiliki.karanasou@ut.ee}
\affiliation{Laboratory of Theoretical Physics, Institute of Physics, University of Tartu, W. Ostwaldi 1, 50411 Tartu, Estonia}

\begin{abstract}In this paper, we study the cosmological dynamics of a nonmetricity-based theory, the so-called Newer General Relativity, using dynamical systems methods for a spatially flat Friedmann–Lemaître–Robertson–Walker spacetime. In previous work, the dynamical behavior of the vacuum solutions was studied across the full parameter space. Here, we extend the analysis to solutions with matter and we consider two models in particular: one involving a single fluid and one with dust and radiation. We focus our study on a physically motivated one-parameter subclass of theories, known as Type 1, for which the post-Newtonian parameters have the same values as in General Relativity. We determine the fixed points, the occurrence of bounces and turnarounds, potential singularities and the emergence of effective dark energy. Finally, we construct the phase diagrams and we discuss the possible cosmological scenarios.
\end{abstract}
\maketitle

\section{Introduction}

The $\Lambda$CDM model, the standard cosmological model, which is based on General Relativity (GR) and involves a cosmological constant $\Lambda$ and Cold Dark Matter (CDM), has been highly successful in explaining a wide range of cosmological phenomena across different scales \cite{Baker:2014zba}. However, recent observations have revealed discrepancies between independent measurements of key observables. These so-called cosmological tensions include the Hubble tension, which refers to the discrepancy in the early- and late-time measurements of the Hubble constant, the $\sigma_8$ tension related to the structure growth rate, as well as tensions in the measurements of the matter density parameter $\Omega_m$ \cite{ Bull:2015stt, Abdalla:2022yfr, DiValentino:2021izs, Schoneberg:2021qvd}. At the same time, in the context of the $\Lambda$CDM model, the observed accelerated expansion of the universe can be explained by introducing dark energy. However, we have limited understanding of the nature of dark energy as well as dark matter.

The aforementioned challenges indicate limitations of the model or even the gravitational theory itself. Several studies attempt to address these issues by exploring cosmological models beyond GR, in the context of modified theories of gravity \cite{Nojiri:2006ri, Nojiri:2010wj, Faraoni:2010pgm, Clifton:2011jh, Bamba:2012cp, Nojiri:2017ncd, Heisenberg:2018vsk, CANTATA:2021ktz, Odintsov:2023weg, Pfeifer:2023cgd}. An interesting candidate is a broad class of theories, known as teleparallel gravity. Teleparallel theories are constructed from an affine connection, which is different from the Levi-Civita connection. In this framework, gravity manifests through the nonmetricity or the torsion of spacetime, while the curvature vanishes identically \cite{BeltranJimenez:2019tjy,Hohmann:2022mlc}. Torsion-based theories belong to the metric teleparallel class, while nonmetricity-based theories correspond to the symmetric teleparallel class.

In this work, we focus on symmetric teleparallel gravity ~\cite{Nester:1998mp,Adak:2005cd,Mol:2014ooa,Adak:2018vzk} which includes scalar-nonmetricity theories~\cite{Jarv:2018bgs,Runkla:2018xrv}, $f(Q)$ gravity~\cite{BeltranJimenez:2017tkd} and Newer General Relativity (Newer GR)~\cite{BeltranJimenez:2017tkd}. Here, we are interested in Newer GR. The action of this theory is similar to the Einstein-Hilbert action, where the Ricci scalar is replaced by the nonmetricity scalar, constructed from five independent quadratic contractions of the nonmetricity tensor. Five constant parameters are introduced as coefficients of these components and they determine the theory. For a particular set of parameter values, we recover the Symmetric Teleparallel Equivalent of GR (STEGR), which is dynamically equivalent to GR. Several aspects of Newer GR have been studied in the literature, including the propagation of gravitational waves~\cite{Hohmann:2018wxu}, the post-Newtonian limit~\cite{Flathmann:2020zyj}, the Hamiltonian formalism~\cite{2020arXiv200703261D}, a pre-metric approach~\cite{Koivisto:2019ggr}, spherically symmetric solutions~\cite{Hohmann:2024phz} and the weak-gravity limit~\cite{Golovnev:2024owe}. Additionally, it has been shown that there are two one-parameter families of Newer GR theories, the so-called Type 1 and Type 2, for which the post-Newtonian limit is satisfied ~\cite{Hohmann:2021ast}, while the Type 2 theory is also ghost-free \cite{Bello-Morales:2024vqk}. Consequently, these theories are potentially viable and worthy of further exploration.

Symmetric teleparallel cosmologies have been studied and four branches of solutions have been identified for a homogeneous and isotropic universe \cite{Hohmann:2021ast}. The three of them correspond to a spatially flat Friedmann–Lemaître–Robertson– Walker geometry, while the fourth branch describes a spatially
curved spacetime. The complete description of symmetric teleparallel cosmologies requires the introduction of an additional function of time $K=K(t)$, along with the scale factor and the lapse function. A standard method for studying the cosmological dynamics is the dynamical systems approach, which involves expressing the cosmological field equations as a system of first-order differential equations. It is then possible to identify the (angular) fixed points and study their stability, which provides information about the asymptotic behavior of the system. Moreover, we are able to determine the existence of a big bang singularity or other types of future finite time singularities, but also future scenarios such as a turnaround followed by a contraction or a bounce followed by an expansion. The dynamical systems approach has been applied in previous works in $f(T)$ gravity ~\cite{Hohmann:2017jao} and general teleparallel quadratic gravity \cite{Hohmann:2026uux}. The dynamics of the three spatially flat branches of Newer GR cosmology in vacuum have also been studied over the full parameter space \cite{Hohmann:2025kxp}. The aim of this paper is to extend this analysis to the non-vacuum case, focusing on Type 1 Newer GR. In particular, we consider two matter models, one that involves a single fluid and one with dust and radiation. For each model, we investigate potential singularities, we determine the fixed points, we study their stability, the occurrence of bounces and turnarounds and the presence of effective dark energy. As in the previous work, we focus only on the flat branches, since observations suggest that the spatial curvature of the universe is almost zero at the present time.

The structure of the paper is as follows. In section~\ref{sec:nmcosmo}, we review the symmetric teleparallel geometry, the framework of Newer General Relativity, the cosmological field equations, the matter models we are interested in and the possibility of finite time singularities. In section ~\ref{sec:type1}, we analyze the cosmological dynamics of Type 1 theories. In particular, we identify singularities, we determine the occurrence of bounces and turnarounds, we find the (angular) fixed points and we study their stability for each matter model. For visualizing the dynamics, we also construct phase diagrams. In section~\ref{sec:conclusion}, we summarize our results and we draw conclusions about the possible cosmological scenarios.

\section{Cosmology in Newer GR}
\label{sec:nmcosmo}
In this section, we provide the fundamentals of symmetric teleparallel gravity and its cosmological dynamics. In particular, in subsection \ref{subsec:ngr}, we introduce Newer General Relativity and in \ref{subsec:cdyn}, we present the cosmological equations in Newer GR. In \ref{subsec:mamo}, we discuss the matter models we consider in our analysis. In \ref{subsec:pheno}, we outline the method for identifying (angular) fixed points, bounces and turnarounds and the emergence of effective dark energy. Finally, in \ref{subsec:singul}, we discuss the conditions for having finite time singularities.

\subsection{Newer General Relativity}
\label{subsec:ngr}
In this subsection, we introduce the basic concepts of symmetric teleparallel gravity and cosmology. In this framework, the dynamical fields are the metric \(g_{\mu\nu}\) and an affine connection \(\Gamma^{\rho}{}_{\mu\nu}\). Gravity arises due to the nonmetricity tensor
\begin{equation}
Q_{\rho\mu\nu} = \nabla_{\rho}g_{\mu\nu}\,,
\end{equation}
while the curvature and the torsion of spacetime vanish identically
\begin{equation}\label{eq:nocurv}
R^{\rho}{}_{\sigma\mu\nu} = \partial_{\mu}\Gamma^{\rho}{}_{\sigma\nu} - \partial_{\nu}\Gamma^{\rho}{}_{\sigma\mu} + \Gamma^{\rho}{}_{\lambda\mu}\Gamma^{\lambda}{}_{\sigma\nu} - \Gamma^{\rho}{}_{\lambda\nu}\Gamma^{\lambda}{}_{\sigma\mu} = 0\,,
\end{equation}
\begin{equation}\label{eq:notors}
T^{\rho}{}_{\mu\nu} = \Gamma^{\rho}{}_{\nu\mu} - \Gamma^{\rho}{}_{\mu\nu} = 0\,.
\end{equation}

Newer GR is described by the following gravitational action
\begin{equation}\label{eq:action}
S_{\text{g}} = -\frac{1}{2\kappa^2}\int\dd^4x\sqrt{-g}(c_1Q^{\mu\nu\rho}Q_{\mu\nu\rho} + c_2Q^{\mu\nu\rho}Q_{\rho\mu\nu} + c_3Q^{\rho\mu}{}_{\mu}Q_{\rho\nu}{}^{\nu} + c_4Q^{\mu}{}_{\mu\rho}Q_{\nu}{}^{\nu\rho} + c_5Q^{\mu}{}_{\mu\rho}Q^{\rho\nu}{}_{\nu})\,
\end{equation}
where \(\kappa^2\) is the gravitational constant and \(c_1, \ldots, c_5\) are  the constant parameters of the theory \cite{BeltranJimenez:2017tkd}. There exist two families of theories whose post-Newtonian parameters are the same as the ones in GR ~\cite{Flathmann:2020zyj}. These families are represented by the following sets of parameter values  ~\cite{Hohmann:2024phz}
\begin{subequations}
\begin{equation}\label{eq:ngrtype1}
c_1 = -\frac{1}{4}\,, \quad
c_2 = \frac{\epsilon}{4} + \frac{1}{2}\,, \quad
c_3 = \frac{1}{4}\,, \quad
c_4 = -\frac{\epsilon}{4}\,, \quad
c_5 = -\frac{1}{2}\,,
\end{equation}
\begin{equation}\label{eq:ngrtype2}
c_1 = -\frac{1}{4}\,, \quad
c_2 = \frac{1}{2}\,, \quad
c_3 = \frac{\epsilon}{2} + \frac{1}{4}\,, \quad
c_4 = 0\,, \quad
c_5 = -\frac{1}{2}\,,
\end{equation}
\end{subequations}
where the first corresponds to the Type 1 subclass and the second to Type 2. They are both one-parameter theories which reduce to the STEGR limit for $\epsilon=0$.

\subsection{Cosmological dynamics}
\label{subsec:cdyn}
Symmetric teleparallel cosmology has been thoroughly investigated and it is described by four branches \cite{Hohmann:2021ast}. Assuming a homogeneous and isotropic energy-momentum tensor that describes a perfect fluid with energy density $\rho$ and pressure $p$, we can express the cosmological field equations as follows. For the first branch, they are given by
\begin{subequations}\label{eq:cosmo1}
\begin{align}
2a_3\dot{K} + 3a_2\dot{H} + a_3K^2 + 3(a_2 + 2a_3)HK + 3(a_1 + 3a_2)H^2 &= \kappa^2\rho\,,\\
-a_2\dot{K} - 2a_1\dot{H} + a_3K^2 - 3a_1H^2 &= \kappa^2p\,.
\end{align}
\end{subequations}
For the second branch, we have the system
\begin{subequations}\label{eq:cosmo2}
\begin{align}
2a_3\frac{\ddot{K}}{K} - a_3\frac{\dot{K}^2}{K^2} + (3a_2 + 10a_3)\frac{H\dot{K}}{K} + (3a_2 + 4a_3)\dot{H} + \frac{9}{4}(a_2 - 2a_3 + a_4)K^2 + 3a_4HK + (3a_1 + 15a_2 + 16a_3)H^2 &= \kappa^2\rho\,,\\
-a_2\frac{\ddot{K}}{K} + (a_2 + a_3)\frac{\dot{K}^2}{K^2} + 4a_3\frac{H\dot{K}}{K} + a_4\dot{K} - 2(a_1 + a_2)\dot{H} + \frac{a_2 - 2a_3 + a_4}{4}K^2 + 2a_4HK + (4a_3 - 3a_1)H^2 &= \kappa^2p\,.
\end{align}
\end{subequations}
For the third branch, the equations take the form
\begin{subequations}\label{eq:cosmo3}
\begin{align}
-2a_3\frac{\ddot{K}}{K} + 3a_3\frac{\dot{K}^2}{K^2} - 3(a_2 + 2a_3)\frac{H\dot{K}}{K} + 3a_2\dot{H} + \frac{21a_2 + 22a_3 - 3a_4}{4}K^2 - 3(6a_2 + 4a_3 - a_4)HK + 3(a_1 + 3a_2)H^2 &= \kappa^2\rho\,,\\
a_2\frac{\ddot{K}}{K} + (a_3 - a_2)\frac{\dot{K}^2}{K^2} + (6a_2 + 4a_3 - a_4)\dot{K} - 2a_1\dot{H} + \frac{21a_2 + 22a_3 - 3a_4}{4}K^2 - 3a_1H^2 &= \kappa^2p\,.
\end{align}
\end{subequations}
For the fourth branch, we have
\begin{subequations}\label{eq:cosmo4}
\begin{align}
-2a_3\frac{\ddot{K}}{K} + 3a_3\frac{\dot{K}^2}{K^2} - 3(a_2 + 2a_3)\frac{H\dot{K}}{K} + 3a_2\dot{H} + \frac{21a_2 + 22a_3 - 3a_4}{4}K^2 - 3(6a_2 + 4a_3 - a_4)HK &\nonumber\\
\phantom{0}+ 3(a_1 + 3a_2)H^2 + 3a_4k\frac{H}{A^2K} + \frac{3}{2}k\frac{2a_1 - a_2 - 4a_3 + a_4}{A^2} + \frac{9}{4}k^2\frac{a_2 - 2a_3 + a_4}{A^4K^2} &= \kappa^2\rho\,,\\
a_2\frac{\ddot{K}}{K} + (a_3 - a_2)\frac{\dot{K}^2}{K^2} + (6a_2 + 4a_3 - a_4)\dot{K} - 2a_1\dot{H} + \frac{21a_2 + 22a_3 - 3a_4}{4}K^2 - 3a_1H^2 &\nonumber\\
\phantom{0}- a_4k\frac{\dot{K}}{A^2K^2}- \frac{1}{2}k\frac{2a_1 - a_2 - 4a_3 + a_4}{A^2} + \frac{1}{4}k^2\frac{a_2 - 2a_3 + a_4}{A^4K^2} &= \kappa^2p\,,
\end{align}
\end{subequations}
where the dot denotes differentiation with respect to time. We note that $k\in \mathbb{R}$ determines the spatial curvature, $H=H(t)$ represents the Hubble parameter, $K=K(t)$ is a function of time that also determines the dynamics of the system and $a_1,...,a_4$ are the parameters of the cosmological field equations. The cosmological parameters are related with the Newer GR parameters in the following way
\begin{equation}\label{eq:cosmopar}
a_1 = 2(c_1 + 3c_3)\,, \quad
a_2 = 2(2c_3 + c_5)\,, \quad
a_3 = 2(c_1 + c_2 + c_3 + c_4 + c_5)\,, \quad
a_4 = 2(c_2 - c_4 + c_5)\,.
\end{equation}

\subsection{Matter models}
 \label{subsec:mamo}
    As in the previous work on the vacuum case, we focus only on the first three branches that describe a spatially flat spacetime ($k = 0$) since flatness is supported by current observations. In contrast to the vacuum case, for which $\rho=p=0$, it is more difficult to analyze the general system for the full parameter space. For this reason, we restrict ourselves to the study of Type 1 Newer GR dynamics. We consider two matter models. The first consists of a single fluid for which
\begin{equation}
p=w\rho,
\end{equation}
where $w$ is the barotropic index. The continuity equation is given by
\begin{equation}
    \label{CE1}
\dot{\rho}+3 (w+1)\rho H=0.
\end{equation}
The second model includes dust and radiation with densities $\rho_{m}$ and $\rho_{r}$ and pressures $p_{m}=0$ and $p_{r}=\rho_r/3$, respectively. Their continuity equations read
\begin{equation}
\dot{\rho}_{m} + 3\rho_{m}H = 0,\quad \dot{\rho}_{r} + 4\rho_{r}H = 0.
\end{equation}
We introduce a new variable $X$ through the following relation
\begin{equation}
X = \frac{\rho_{r}}{\rho_{m} + \rho_{r}},
\end{equation}
as well as the total matter density
\begin{equation}
\label{Xpar}
\rho=\rho_{m}+\rho_{r}.
\end{equation}
The continuity equations then take the following form
\begin{equation}
\label{CE2}
\dot{\rho} + \rho H(X + 3) = 0, \quad\dot{X}+ HX(1 - X) = 0.
\end{equation}

We emphasize that in this work we restrict ourselves to minimally coupled matter and assume that the matter Lagrangian does not depend on the symmetric teleparallel connection. Consequently, the hypermomentum tensor vanishes identically. The more general case could be considered in future work.

\subsection{Phenomenology}
\label{subsec:pheno}
At this point, it is useful to introduce some important topics in the study of cosmological dynamics. As we shall see in the next sections, we are able to express the equations with respect to the first-order time derivatives of the dynamical variables, which take the form of rational functions which are homogeneous of second order. We are then able to investigate the following aspects.

\subsubsection{Fixed points}
The behavior of the dynamical system can be determined by studying the fixed points, which are solutions of the cosmological equations for
\begin{equation}
\dot{H}=\dot{K}=0
\end{equation}
in the case of a a single fluid or
\begin{equation}
\dot{H}=\dot{K}=\dot{X}=0
\end{equation}
for dust and radiation. In order to study the stability of these points, we construct the Jacobi matrix of the system and we compute the eigenvalues at each fixed point. Positive values correspond to repellers, negative values describe attractors while eigenvalues with opposite sign correspond to saddle points. Vanishing eigenvalues need further investigation.

\subsubsection{Angular fixed points}
It is useful to determine the fixed points for angular directions as well. These points correspond to the solutions of the following equations
\begin{equation}
\dot{H}K-\dot{K}H=0,
\end{equation}
for a single fluid and
\begin{equation}
\dot{H}K-\dot{K}H=0, \quad \dot{X}=0,
\end{equation}
for dust and radiation. The stability analysis follows an approach similar to the one described for the fixed points. However, for the angular dynamics, we are able to restrict the study of the system on the unit circle. Thus, we introduce the normalized variables
\begin{equation}
\bar{H} = \frac{H}{\sqrt{H^2 + K^2}}\,, \quad
\bar{K} = \frac{K}{\sqrt{H^2 + K^2}}\,,
\end{equation}
for which $\bar{H}^2+\bar{K}^2=1$  and we construct the Jacobi matrix for the system
\begin{equation}
\dot{\bar{H}}=	\frac{K (K \dot{H}-H \dot{K})}{\left(H^2+K^2\right)^2},\quad \dot{\bar{K}}=\frac{H (H \dot{K}-K \dot{H})}{\left(H^2+K^2\right)^2}\,.
\end{equation}

\subsubsection{Bounces and Turnarounds}
It is also interesting to investigate the existence of bounces and turnarounds. This is achieved by studying the behavior of $\dot{H}$ at $H=0$. A turnaround corresponds to $\dot{H}<0$ while a bounce occurs if $\dot{H}>0$.

\subsubsection{Effective dark energy}
It is instructive to compare the dynamics of the Newer GR cosmological model with the dynamics of the $\Lambda$CDM model. For this purpose, we express the cosmological equations in the form of the Friedmann equations as
\begin{equation}
3H^2-\kappa ^2 \rho = \kappa^2 \rho_{\lambda},\quad
-2\dot{H}-3H^2-\kappa ^2 w\rho  = \kappa^2 p_{\lambda} ,
\end{equation}
for the single fluid model and as
\begin{equation}
3H^2-\kappa ^2 \rho = \kappa^2 \rho_{\lambda},\quad
-2\dot{H}-3H^2-\frac{1}{3}\kappa^2X\rho = \kappa^2 p_{\lambda} ,
\end{equation}
for the dust and radiation case. Here we introduce the effective energy density $\rho_{\lambda}$ and pressure $p_{\lambda}$ of dark energy. The effective barotropic index is given by
\begin{equation}
w_{\lambda}=\frac{p_{\lambda}}{\rho_{\lambda}}.
\end{equation}
For $w_{\lambda}<-1$, there is phantom dark energy, for $w_{\lambda}=-1$, it corresponds to vacuum dark energy while for $w_{\lambda}>-1$, no phantom dark energy emerges.

\subsection{Finite time singularities}
 \label{subsec:singul}
Before we proceed with the analysis of each branch, we would also like to discuss the
potential appearance of finite time singularities. There are different types
of singularities that could be classified into four categories according to the behavior of $H$ and $\dot{H}$ near the singularity, as previously discussed in the context of $f(T)$ theory \cite{Hohmann:2017jao}. For a singularity at time $t_0$, it is standard to approximate the Hubble parameter near the singularity by the asymptotic behavior
\begin{equation}
\label{singH}
H(t) = H_0 +\frac{h}{|t - t_0 |^k},
\end{equation}
where $H_0, h, k$ are real constants.
 We can also write
 \begin{equation}
\label{sing}
\dot{H} = \pm kh
\left(\frac{H-H_0} {h}\right)^{1+ \frac{1}{k}}.
 \end{equation}
The positive sign corresponds to future singularities ($t < t_0$), while the negative sign corresponds to past singularities ($t > t_0$). The different types of singularities are determined by the value of the parameter $k$, leading to the following classification:
Type I: For $k \ge 1$, both $H$ and $\dot{H}$ diverge at the singularity and thus, we can set $H_0 = 0$ for simplicity. The singularity that appears in the past of an expanding universe, it is called Big Bang. A future expanding singularity is called Big Rip, while a future collapsing singularity is called Big Crunch.
Type II: For $-1 < k <0$, $H$ is finite while $\dot{H}$ diverges. These singularities are called sudden singularities.
Type III: For $0 < k < 1$, the behavior is similar to the type I case. The only difference is related to the asymptotic behavior of the scale factor $A(t)$.
Type IV: For $k< -1$ with $k \in \mathbb{Z}$, both $H$ and $\dot{H}$ remain finite at the singularity, while higher time derivatives diverge.

\section{Type 1 Newer GR}
\label{sec:type1}

In Type 1 Newer GR, the cosmological parameters reduce to
\begin{equation}
a_1=1, \quad a_2=0, \quad a_3=0, \quad a_4=\epsilon,
\end{equation}
and the system is simplified substantially. As we shall see, in this case the first cosmological equation of each branch takes the form of a constraint and we follow the same approach to solve the system. We solve the constraint equation with respect to $\rho$, we take its derivative and we combine it with the continuity equation in order to eliminate $\rho$ and $p$. In the case of a single fluid, the system is described by the variables $H,K$ and the parameters $\epsilon, w$, while for dust and radiation, the system is described by the variables $H,K,X$ and the parameter $\epsilon$.

\subsection{Branch 1}
This branch corresponds to GR dynamics and for this reason we discuss it briefly. The system is given by
\begin{subequations}
\begin{align}
3 H^2&=\kappa ^2 \rho , \\
\label{T1B1E2}
-2 \dot{H}-3 H^2&=\kappa ^2 p.
\end{align}
\end{subequations}
Although solving the system for this branch is straightforward, we apply the method outlined above to maintain in order to illustrate the treatment of the more involved Branches 2 and 3. We solve the first equation with respect to $\rho$
\begin{equation}
\label{rho1}
\rho = \frac{3 H^2}{\kappa ^2}.
\end{equation}
Differentiation with respect to time yields
\begin{equation}
\label{drho1}
    \dot{\rho }= \frac{6 H \dot{H}}{\kappa ^2}.
\end{equation}

\subsubsection{Single Fluid}
In the case of the single fluid, substituting \eqref{rho1} and \eqref{drho1} into the continuity equation \eqref{CE1} yields an expression that involves only the variable $H$ and its derivative. Thus, the system reduces to
\begin{equation}
 \dot{H}= -\frac{3}{2} (w+1) H^2.
\end{equation}
For this branch, there are no bounces or turnarounds, since at $H=0$, the derivative of $H$ vanishes $\dot{H}=0$. Regarding fixed points, apart from the trivial one $H=0$, whose eigenvalues vanish, we find that for the special value of the parameter $w=-1$, every point in phase space is a fixed point with vanishing eigenvalues as well. This corresponds to the vacuum de Sitter solution with constant $H$ and a cosmological constant.

\subsubsection{Dust and Radiation}
In a similar manner, by substituting \eqref{rho1} and \eqref{drho1} into the continuity equation \eqref{CE2}, we get an expression that involves only the variables $H$, $X$ and their derivatives. The dynamical system then takes the form
\begin{subequations}
\begin{align}
\dot{H}&= -\frac{1}{2} H^2 (X+3), \\
\dot{X}&= H (X-1) X.
\end{align}
\end{subequations}
There are no bounces or turnarounds in this system either, since the condition $H=0$ implies $\dot{H}=0$. We find only the fixed point $H=0$ with vanishing eigenvalues. The angular dynamics admits no additional fixed points.

\subsection{Branch 2}\label{ssec:type12}

We continue with the study of the second branch, which deviates from the GR dynamics. The dynamical system is described by the following equations
\begin{subequations}
\begin{align}
\label{con2s}
3 H^2+3 H K \epsilon  +\frac{9 K^2 \epsilon }{4}&=\kappa ^2 \rho, \\
-2 \dot{H} -3 H^2+\dot{K} \epsilon+\frac{1}{4} K \epsilon  (8 H+K)&=\kappa ^2 p.\label{B2SF3}
\end{align}
\end{subequations}
In order to solve the system, we attempt to eliminate the constraint equation. We solve \eqref{con2s} with respect to $\rho$
\begin{equation}
\label{rho2}
\rho=\frac{3 \left(4 H^2+4 H K \epsilon +3 K^2 \epsilon \right)}{4 \kappa ^2},
\end{equation}
keeping in mind that this expression should be non-negative. We also differentiate this expression with respect to time
\begin{equation}
\label{drho2}
\dot{\rho }=\frac{3 (4 H \dot{H}+2 H \dot{K} \epsilon +2 K \dot{H} \epsilon +3 K \dot{K} \epsilon )}{2 \kappa ^2}.
\end{equation}

\subsubsection{Single Fluid}
By substituting \eqref{rho2} and  \eqref{drho2} into the continuity equation \eqref{CE1}, we get an expression which involves only the variables $H,K$ and their derivatives. Combining this with \eqref{B2SF3}, we find that the system takes the following form
\begin{subequations}
\begin{align}
\dot{H}&= -\frac{K \epsilon  \left(8 H^2+3 w (4 H+3 K)^2-8 H K-3 K^2\right)+12 H^2 (w+1) (4 H+3 K)}{8 (4 H+K (\epsilon +3))}, \\
\dot{K}&= \frac{K \left(4 H^2 (3 w-7)+4 H K ((3 w-2) \epsilon -5)+K^2 (9 w-1) \epsilon \right)}{4 (4 H+K (\epsilon +3))}.
\end{align}
\end{subequations}
Thus, we managed to eliminate the constraint and to obtain an autonomous two-dimensional system. An important and remarkable property of this system is its integrability. We can find a function
\begin{equation}
	Y(H,K)=5\ln \left(\frac{8 H^2+8 H K \epsilon +6 K^2 \epsilon }{H^2+K^2}\right)-3 (w+1) \ln \frac{K^2(2H+K)}{(H^2+K^2)^{3/2}}-\frac{9w - 1}{2}\ln (H^2 + K^2)
\end{equation}
which turns out to be constant along the trajectories, \(\dot{Y} = 0\), which will be helpful for solving these trajectories later; each trajectory is characterized by a constant value of this function \(Y\).

We further notice that a potential singularity arises on the surface
\begin{equation}
   \label{sinsur}
   4 H+(\epsilon +3)K =0.
\end{equation}
It easy to check that for $H_0=-(\epsilon +3)K_0/4$, the numerators of $\dot{H}$ and $\dot{K}$ are finite. This implies that the only possible singularity is Type II. We can approximate $\dot{H}$ and $\dot{K}$ around the singular point as
\begin{subequations}
\begin{align}
\dot{H}&\approx\frac{ H_0^3 (9 w-1) (\epsilon -3) \epsilon  (\epsilon +1)}{2(\epsilon +3)^3}(H-H_{0})^{-1}, \\
\dot{K}&\approx- \frac{K_0^3 (9 w-1) (\epsilon -3) (\epsilon +1)}{16(\epsilon+3)}(K-K_{0})^{-1}.
\end{align}
\end{subequations}
Comparing with \eqref{sing}, we conclude that $k=-1/2$ and thus, it is a sudden singularity. We can also approximate $H$ and $K$ as functions of time around the singularity as follows
\begin{subequations}
\begin{align}
H(t)&\approx H_0+a|t-t_0|^{1/2}, \\
K(t)&\approx K_0+b|t-t_0|^{1/2},
\end{align}
\end{subequations}
where
\begin{subequations}
\begin{align}
a&=\sqrt{\frac{ H_0^3 (1-9 w) (\epsilon -3) \epsilon  (\epsilon +1)}{(\epsilon +3)^3}},\\
b&=\sqrt{\frac{K_0^3 (9 w-1) (\epsilon -3) (\epsilon +1)}{8(\epsilon+3)}}.
\end{align}
\end{subequations}
We also have to consider the following special cases:
\begin{enumerate}
\item
For $\epsilon=0$, we retrieve the GR dynamics.
\item
For $\epsilon=-1$, the system reduces to
\begin{subequations}
\begin{align}
\dot{H}&= \frac{1}{16} \left(-24 H^2 (w+1)+2 H K (9 w-1)+3 K^2 (9 w-1)\right),\\
\dot{K}&= \frac{1}{8} K (2 H (3 w-7)-9 K w+K) ,
\end{align}
\end{subequations}
and thus, it is not singular.
\item
For $\epsilon=3$, the system reduces to
\begin{subequations}
\begin{align}
\dot{H}&=-\frac{3}{16}  \left(8 H^2 (w+1)+2 H K (9 w-1)+K^2 (9 w-1)\right),\\
\dot{K}&= \frac{1}{8} K (2 H (3 w-7)+K (9 w-1)) ,
\end{align}
\end{subequations}
and it is not singular either.
\item
For $\epsilon=-3$, the system reduces to
\begin{subequations}
\begin{align}
\dot{H}&= -\frac{3 \left(16 H^3 (w+1)+4 H^2 K (1-9 w)+8 H K^2 (1-9 w)+3 K^3 (1-9 w)\right)}{32 H}, \\
\dot{K}&= \frac{K \left(4 H^2 (3 w-7)+4 H K (1-9 w)+3 K^2 (1-9 w)\right)}{16 H}.
\end{align}
\end{subequations}
It is easy to show that this case involves a sudden singularity.
\item
For $w=1/9$, the system reduces to
\begin{equation}
\dot{H}= -\frac{5}{3}  H^2,\quad \dot{K}= -\frac{5}{3}  H K,
\end{equation}
which implies that it is not singular.
\end{enumerate}
In order to determine the occurrence of bounces or turnarounds, we investigate the behavior of $\dot{H}$ at $H=0$. We have
\begin{equation}
\dot{H}=\frac{3 K^2 (1-9 w) \epsilon }{8 (\epsilon +3)}.
\end{equation}
Taking into account the condition $\rho\ge 0$ as well, we notice that the occurrence of a bounce or a turnaround requires positive values of $\epsilon$. A bounce occurs for $w<1/9$ while a turnaround for $w>1/9$.

The effective barotropic index for this system takes the following form
\begin{equation}
w_{\lambda}=\frac{4 H^2 (3 w+1)+4 H K (3 w \epsilon +2)+3 K^2 (3 w \epsilon +1)}{3 (4 H+3 K) (4 H+K (\epsilon +3))}.
\end{equation}
Consequently, at a bounce or turnaround point, it reduces to
\begin{equation}
w_{\lambda}=\frac{3 w \epsilon +1}{3 \epsilon +9}.
\end{equation}

\begin{figure}[tbh]
\includegraphics[width=8cm]{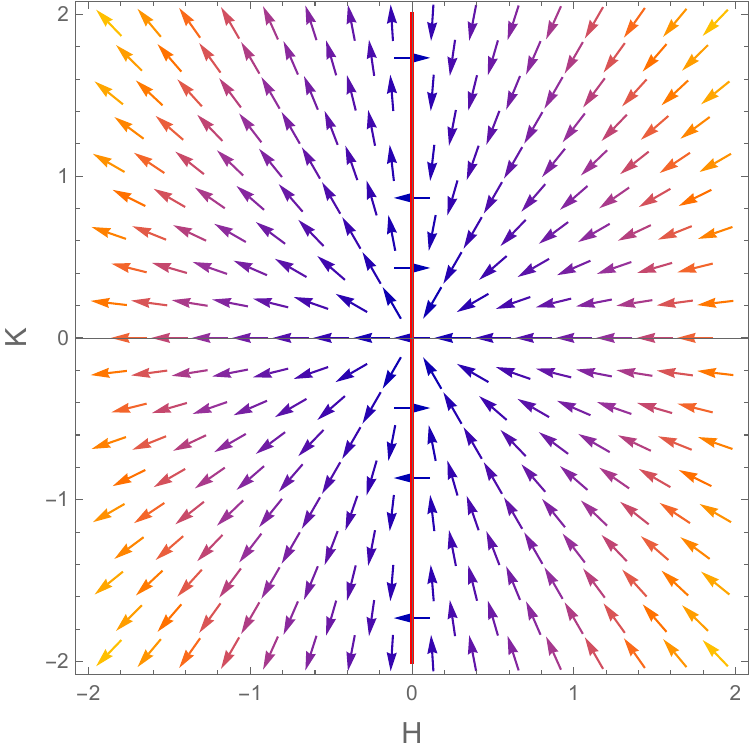}
\caption{Phase diagram near the fixed point $H=0$ with $w=1/9$ in the case of single fluid in Branch 2 for $\epsilon=1$. The red line represents the line $H=0$.}
\label{pd1}
\end{figure}

\begin{figure}[tbh]
\includegraphics[width=16.5cm]{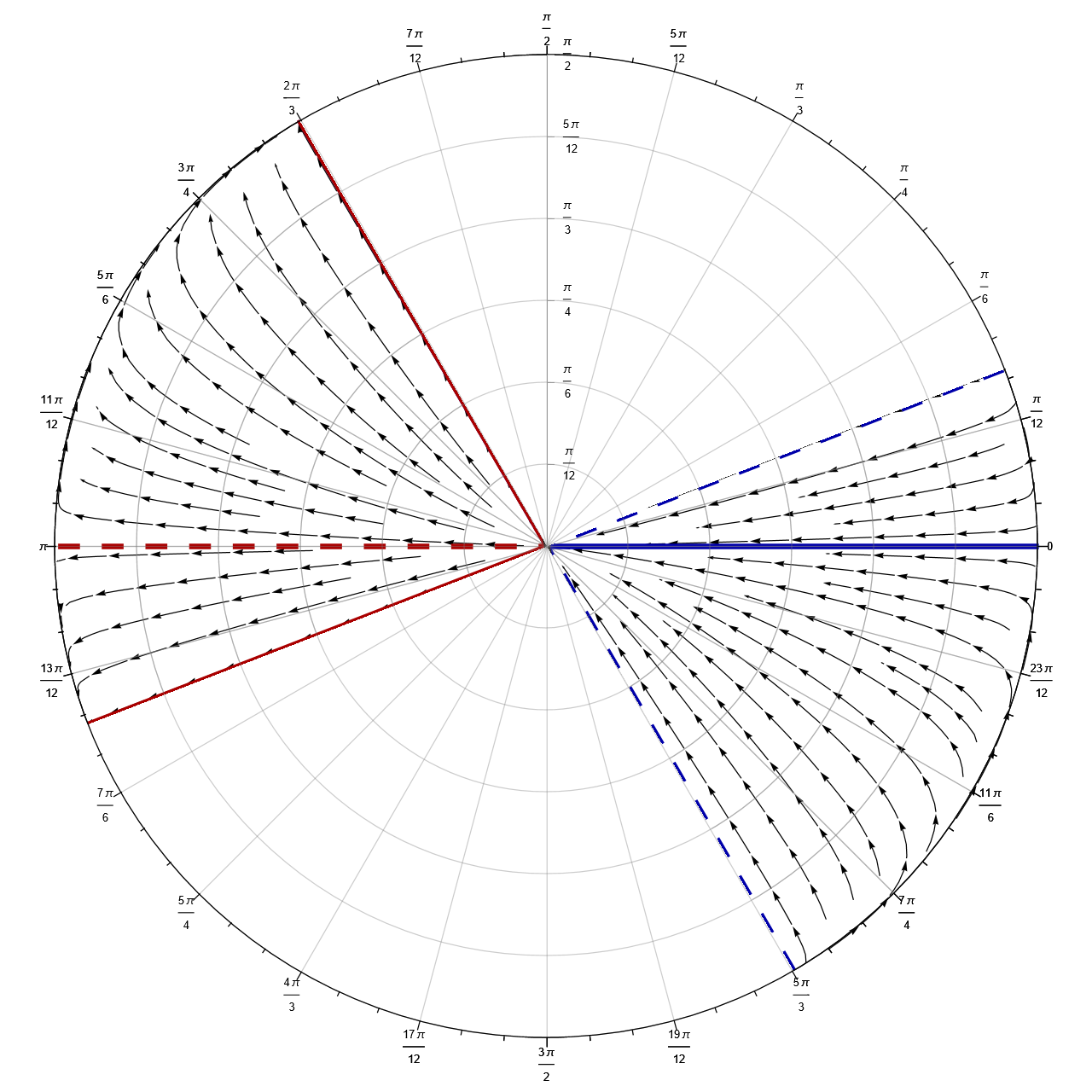}
\caption{Phase diagram for the single fluid in Branch 2 for the case $\epsilon<-1$ and $w<1/9$. We have set $\epsilon=-2$ and $w=0$.}
\label{B2SF-2a}
\end{figure}

\begin{figure}[tbh]
\includegraphics[width=16.5cm]{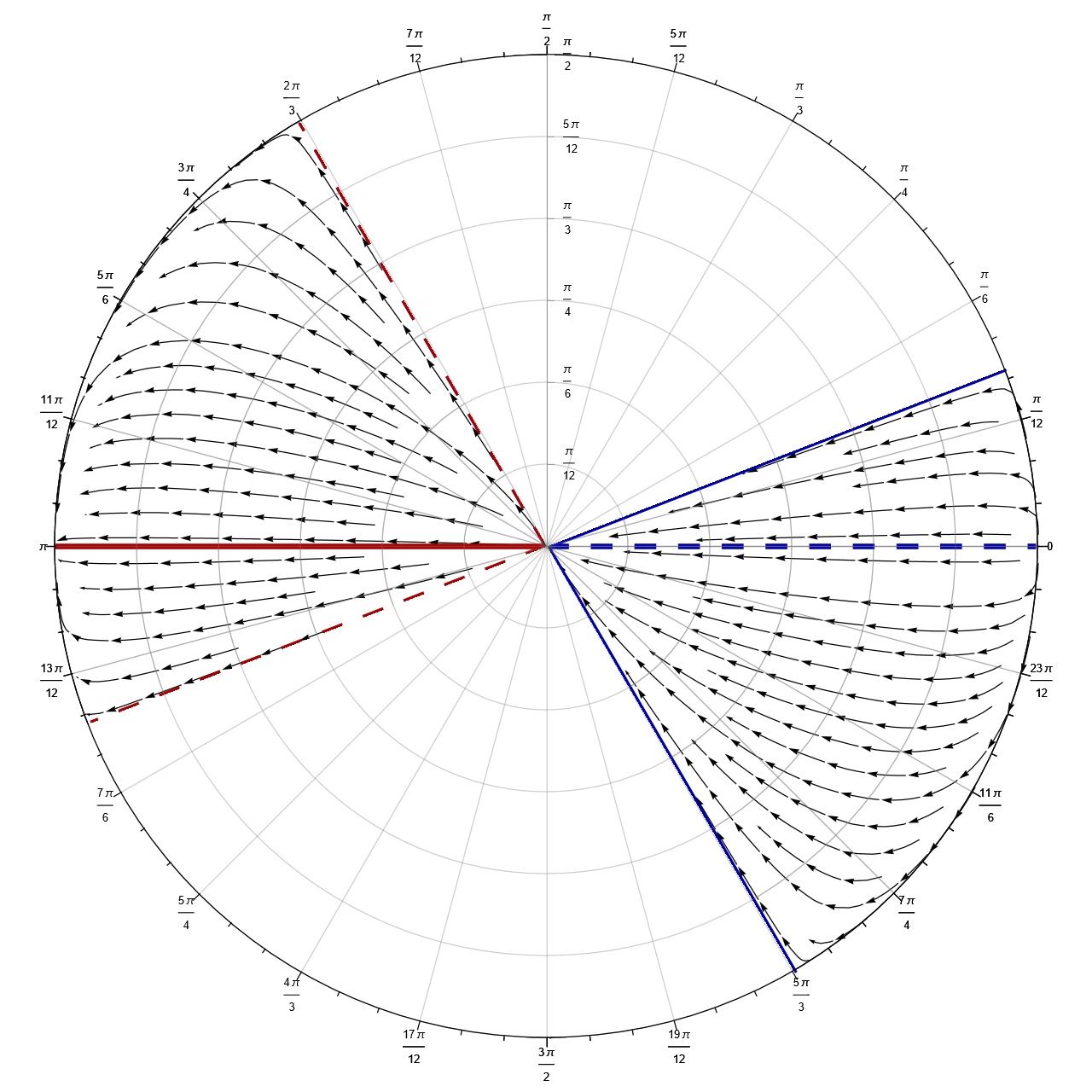}
\caption{Phase diagram for the single fluid in Branch 2 for the case $\epsilon<-1$ and $w>1/9$. We have set $\epsilon=-2$ and $w=1/3$. }
\label{B2SF-2b}
\end{figure}

\begin{figure}[tbh]
\includegraphics[width=16.5cm]{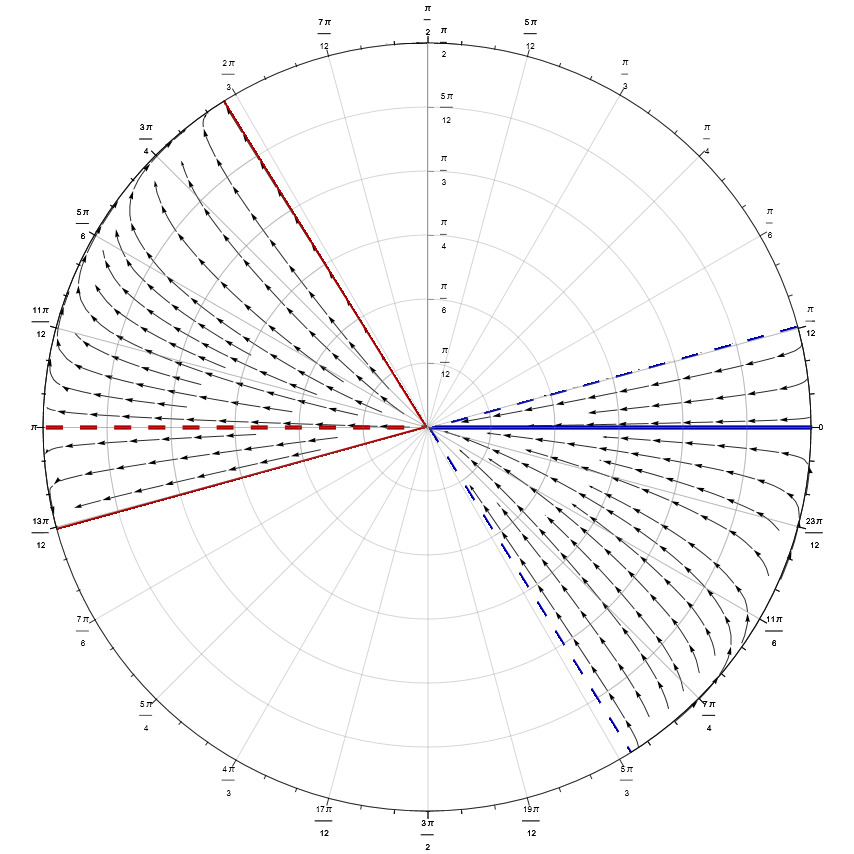}
\caption{Phase diagram for the single fluid in Branch 2 for the special case $\epsilon=-3$ with $w<1/9$. We have set $w=0$. }
\label{B2SF-3a}
\end{figure}

\begin{figure}[tbh]
\includegraphics[width=16.5cm]{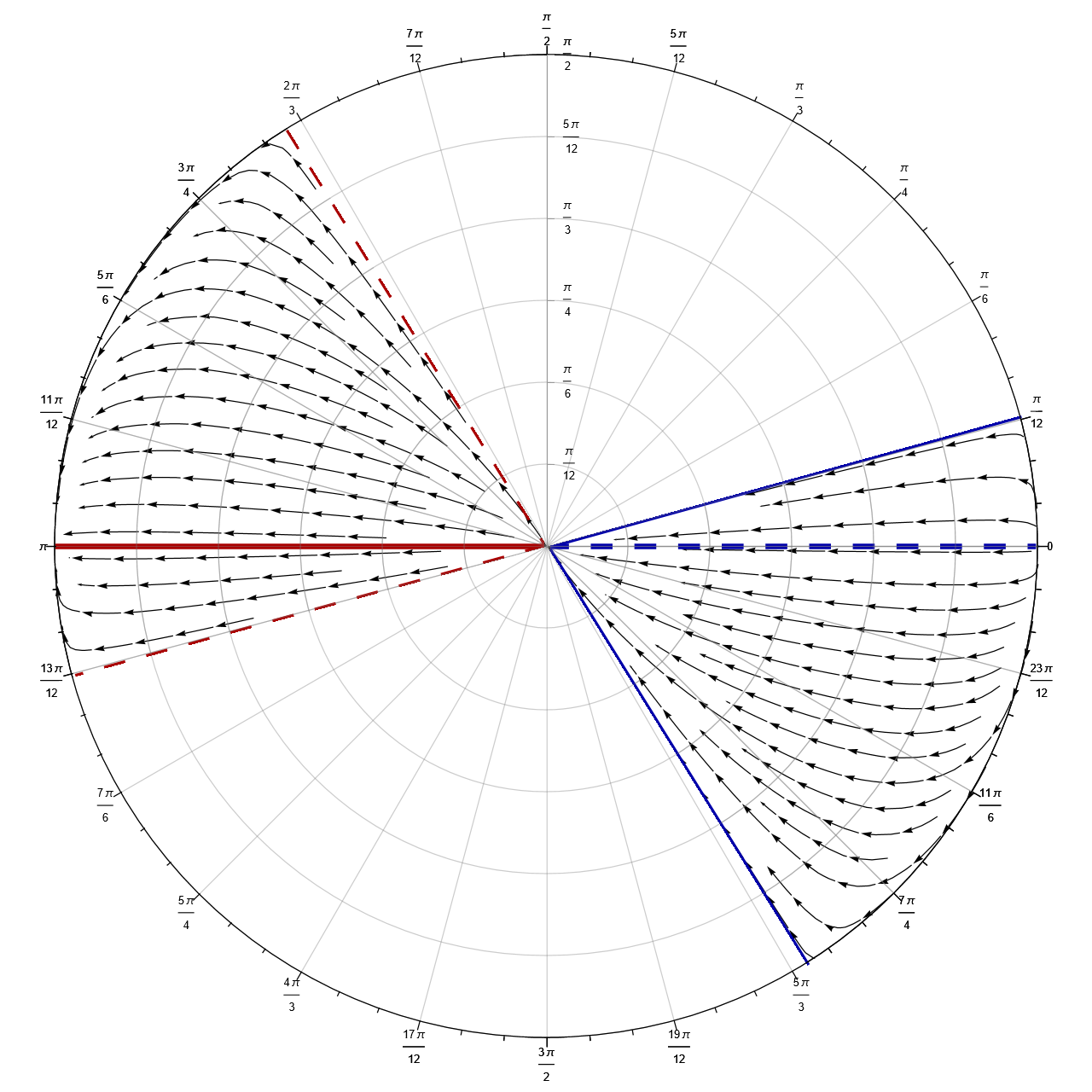}
\caption{Phase diagram for the single fluid in Branch 2 for the special case $\epsilon=-3$ with $w>1/9$. We have set $w=1/3$.}
\label{B2SF-3b}
\end{figure}

\begin{figure}[tbh]
\includegraphics[width=16.5cm]{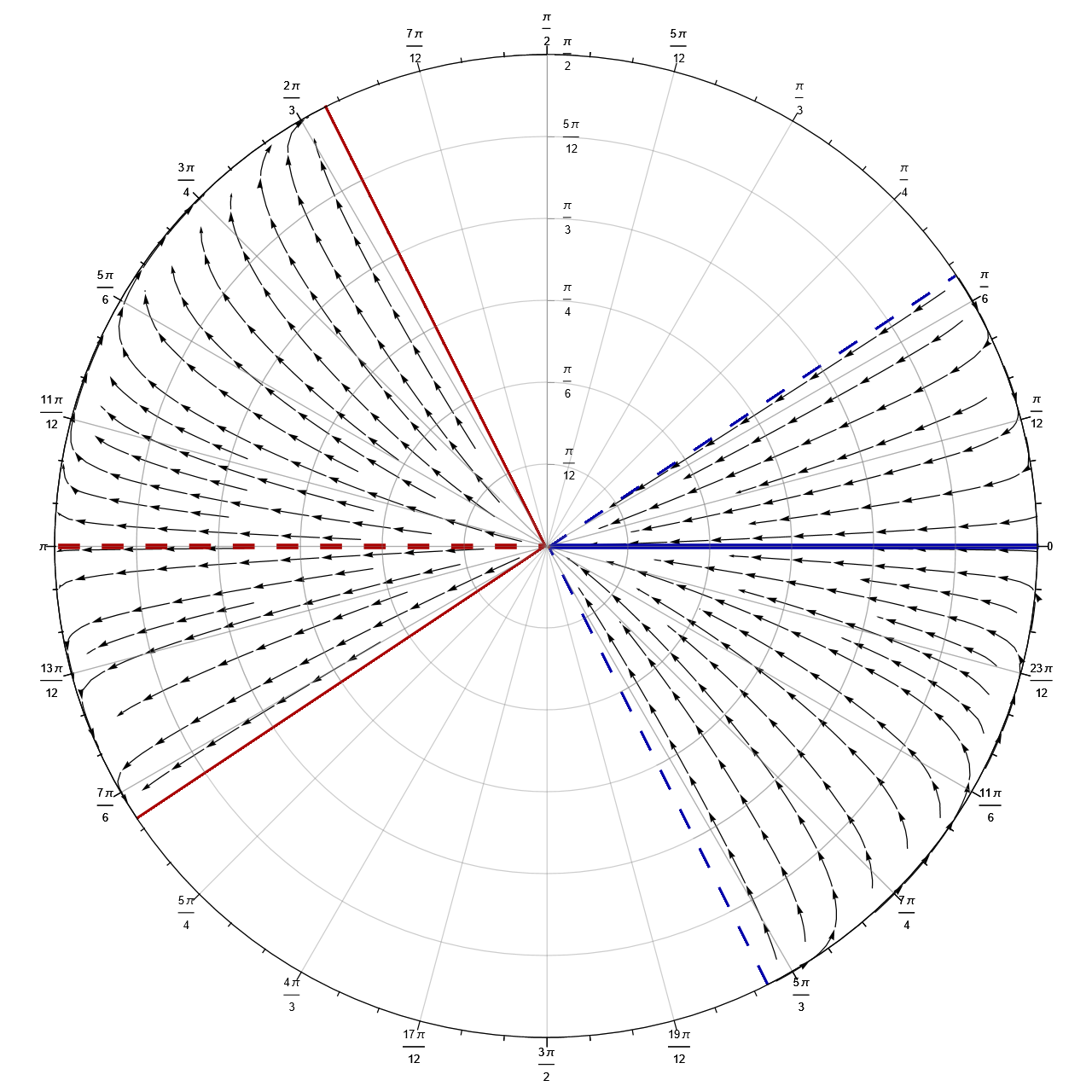}
\caption{Phase diagram for the single fluid in Branch 2 for the special case $\epsilon=-1$ with $w<1/9$. We have set $w=0$. }
\label{B2SF-1a}
\end{figure}

\begin{figure}[tbh]
\includegraphics[width=16.5cm]{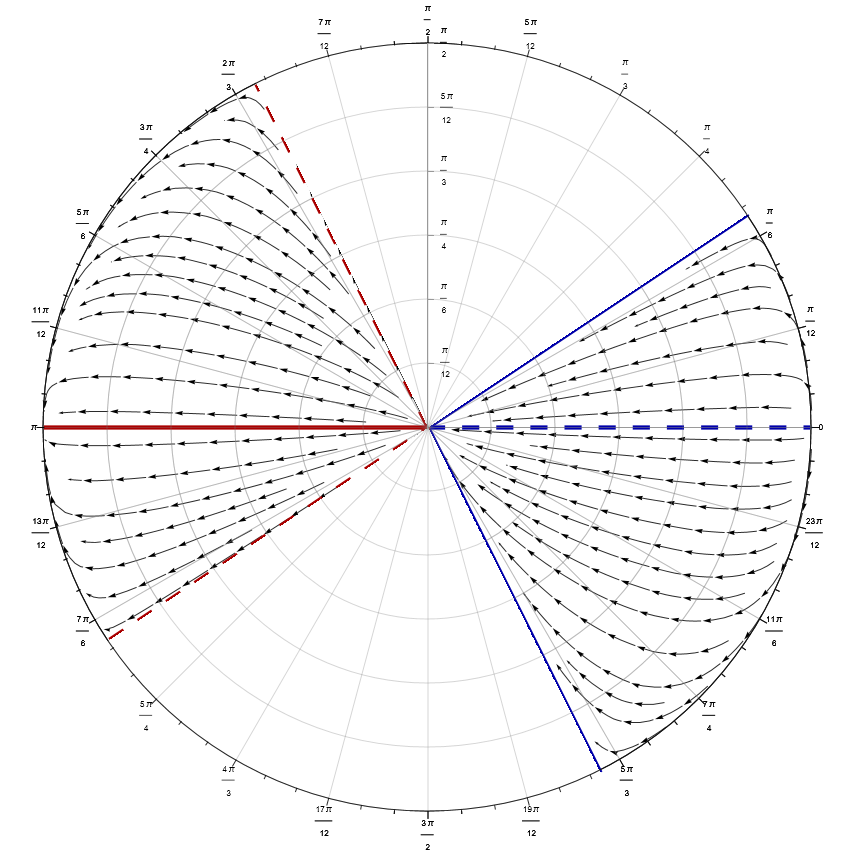}
\caption{Phase diagram for the single fluid in Branch 2 for the special case $\epsilon=-1$ with $w>1/9$. We have set $w=1/3$.}
\label{B2SF-1b}
\end{figure}

\begin{figure}[tbh]
\includegraphics[width=16.5cm]{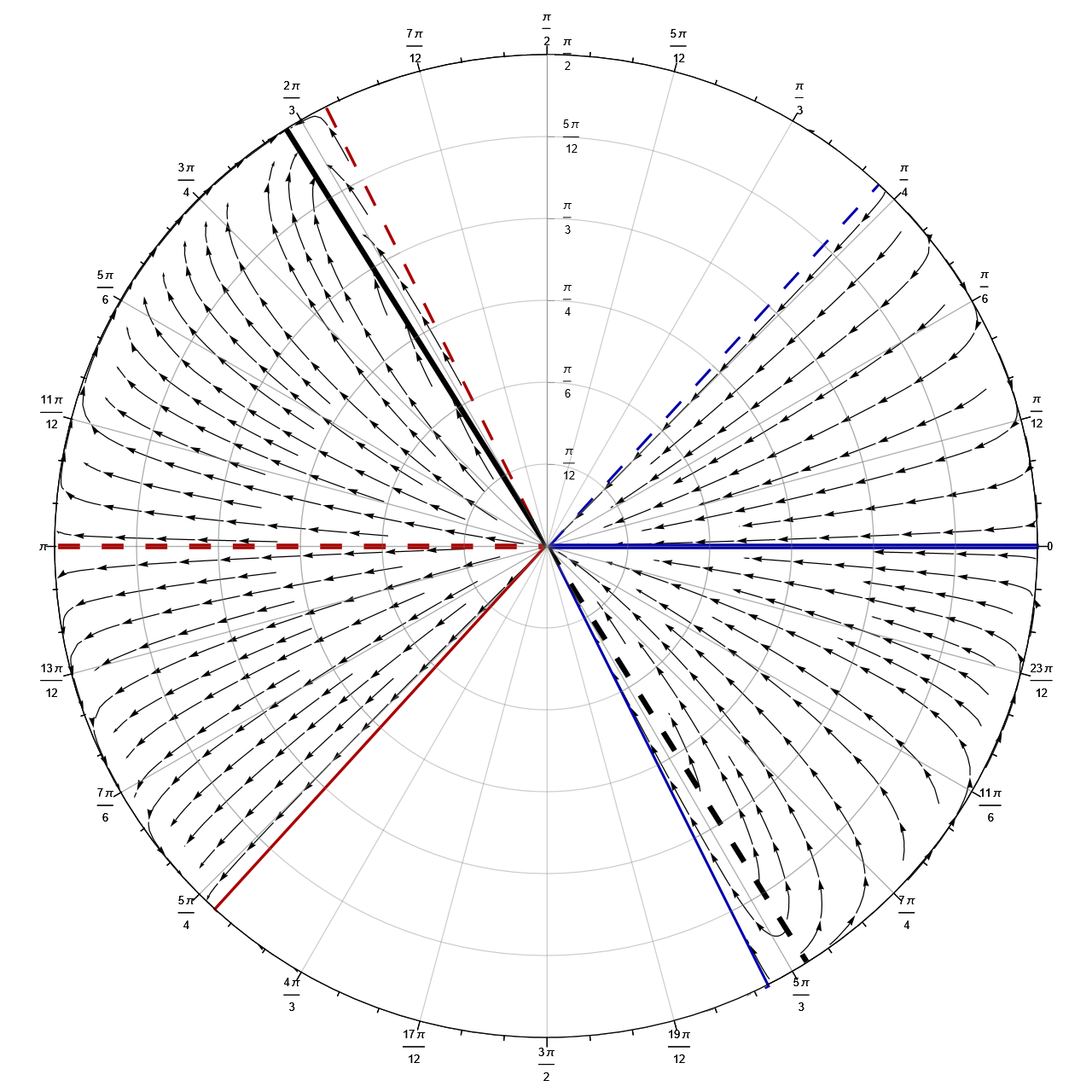}
\caption{Phase diagram for the single fluid in Branch 2 for the case $-1<\epsilon<0$ and $w<1/9$. We have set $\epsilon=-1/2$ and $w=0$.}
\label{B2SF-05a}
\end{figure}

\begin{figure}[tbh]
\includegraphics[width=16.5cm]{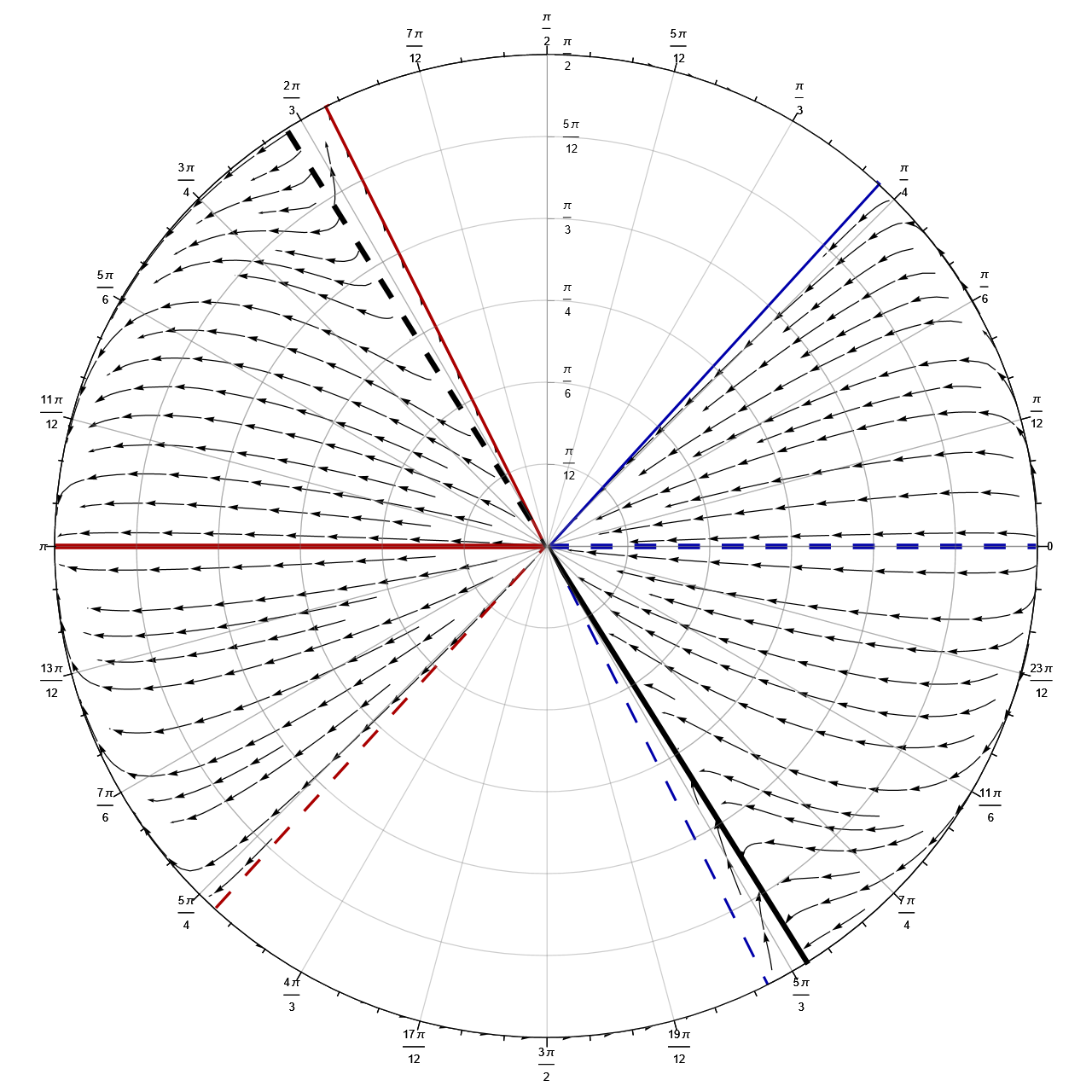}
\caption{Phase diagram for the single fluid in Branch 2 for the case $-1<\epsilon<0$ and $w>1/9$. We have set $\epsilon=-1/2$ and $w=1/3$.}
\label{B2SF-05b}
\end{figure}

\begin{figure}[tbh]
\includegraphics[width=16.5cm]{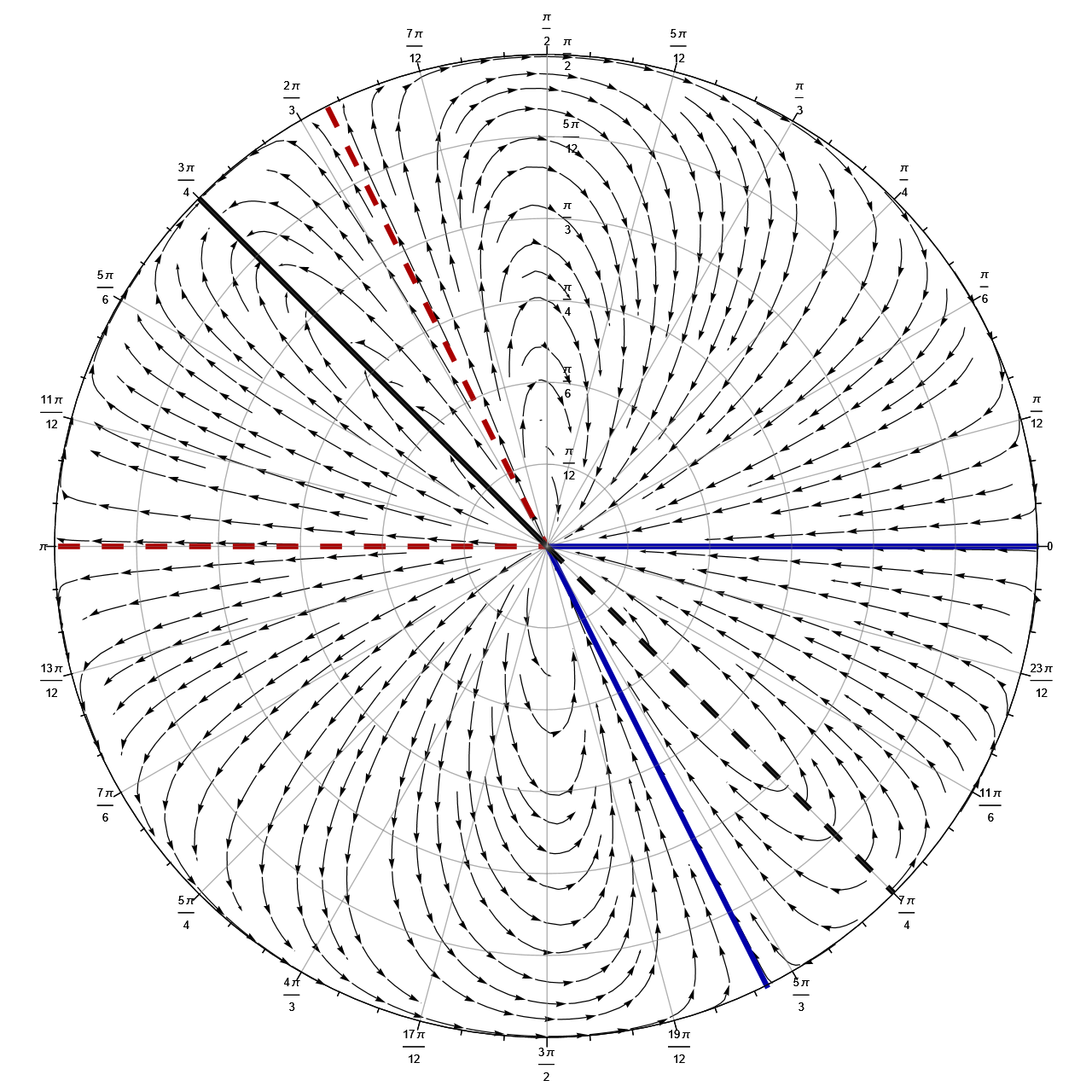}
\caption{Phase diagram for the single fluid in Branch 2 for the case $0<\epsilon<3$ and $w<1/9$. We have set $\epsilon=1$ and $w=0$. }
\label{B2SF1a}
\end{figure}

\begin{figure}[tbh]
\includegraphics[width=16.5cm]{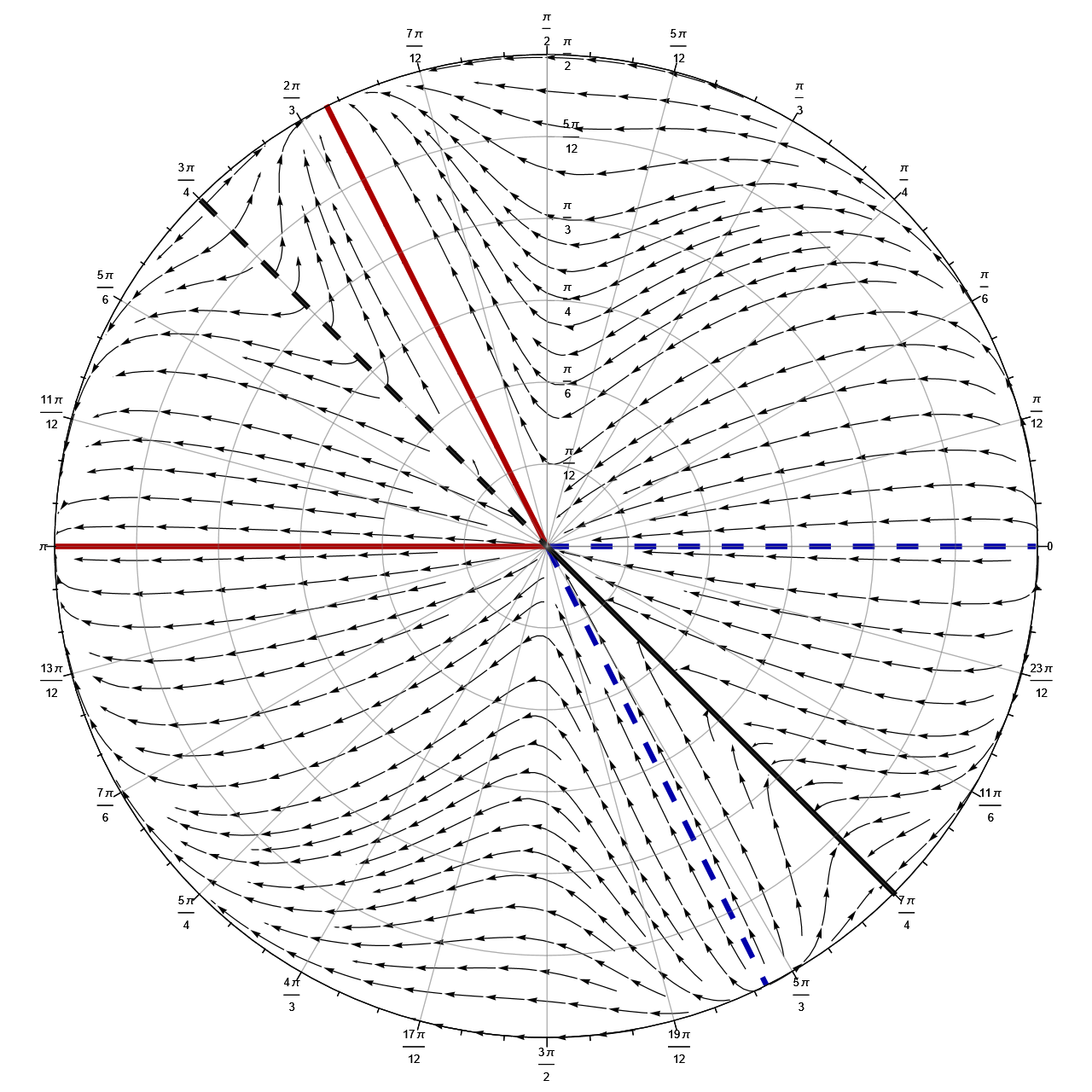}
\caption{Phase diagram for the single fluid in Branch 2 for the case $0<\epsilon<3$ and $w>1/9$. We have set $\epsilon=1$ and $w=1/3$.}
\label{B2SF1b}
\end{figure}

\begin{figure}[tbh]
\includegraphics[width=16.5cm]{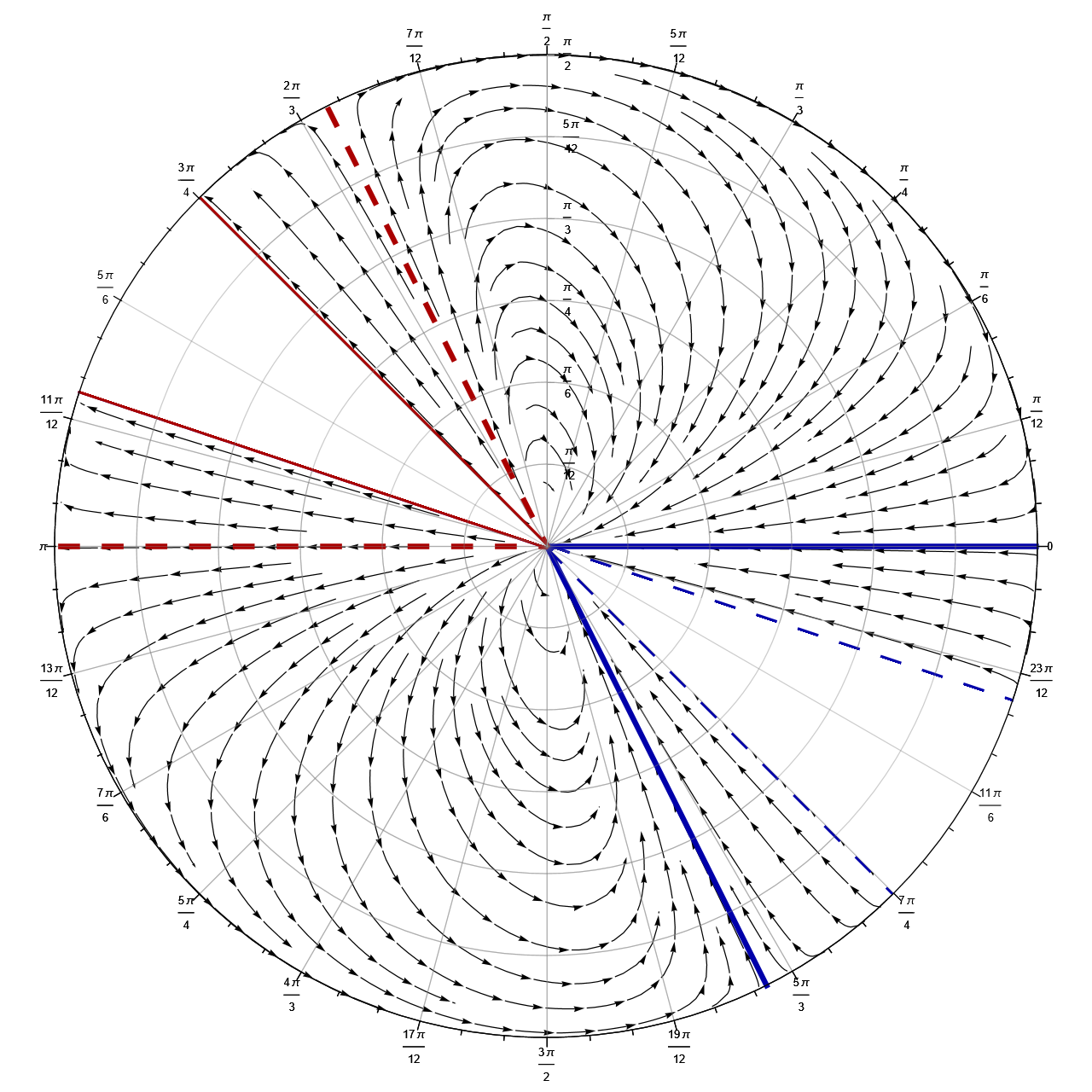}
\caption{Phase diagram for the single fluid in Branch 2 for the case $\epsilon>3$ and $w<1/9$. We have set $\epsilon=4$ and $w=0$. }
\label{B2SF4a}
\end{figure}

\begin{figure}[tbh]
\includegraphics[width=16.5cm]{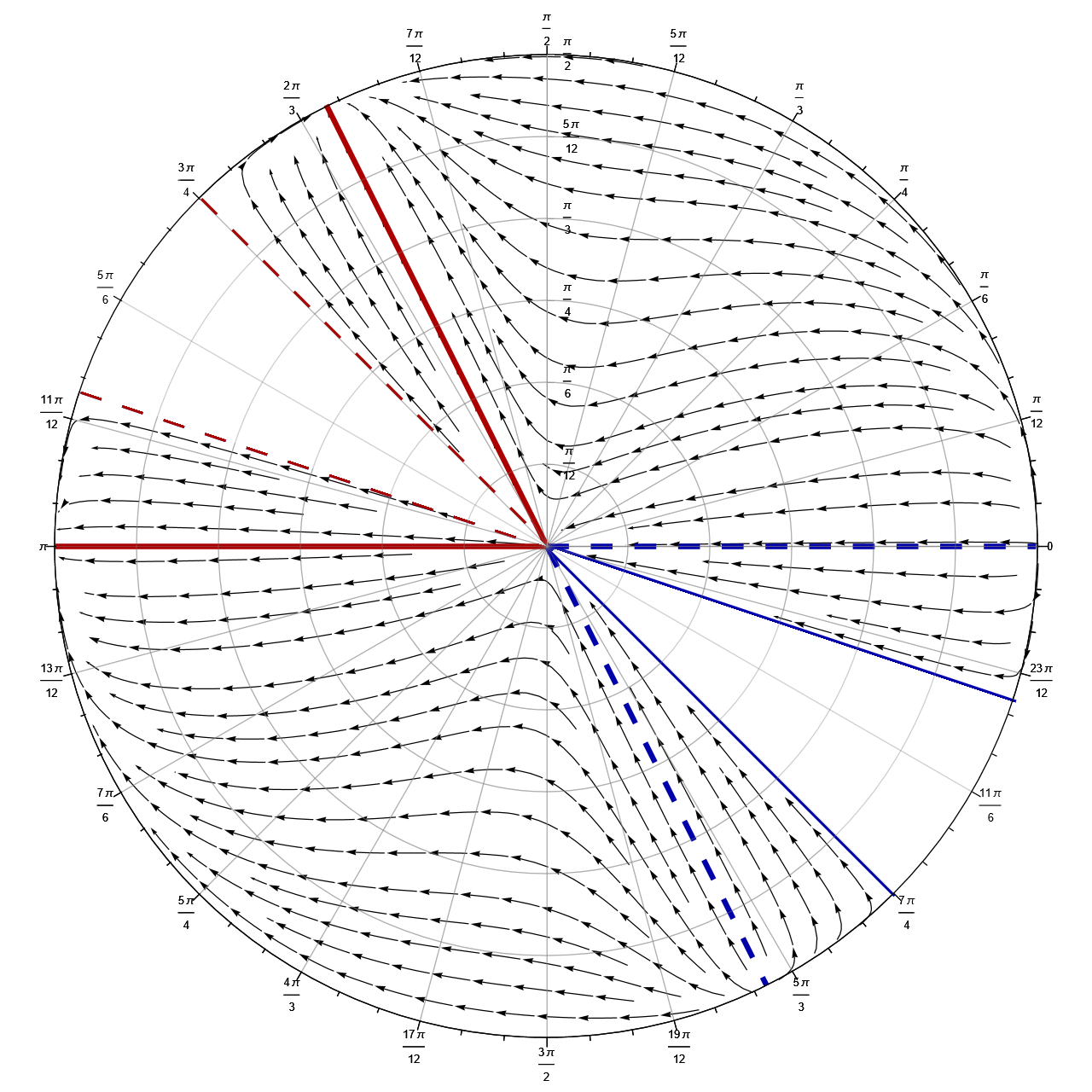}
\caption{Phase diagram for the single fluid in Branch 2 for the case $\epsilon>3$ and $w>1/9$. We have set $\epsilon=4$ and $w=1/3$.}
\label{B2SF4b}
\end{figure}

\begin{figure}[tbh]
\includegraphics[width=16.5cm]{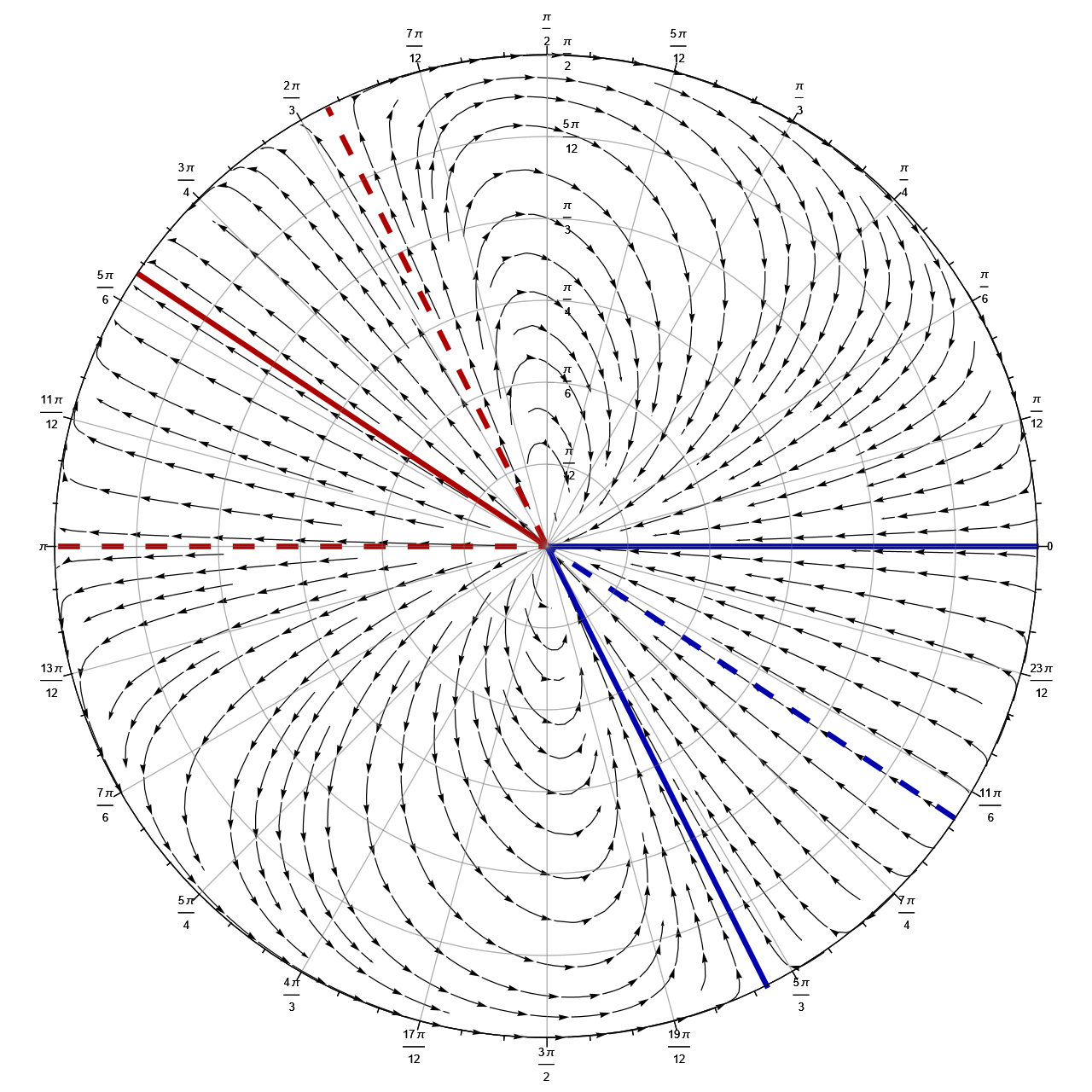}
\caption{Phase diagram for the single fluid in Branch 2 for the special case $\epsilon=3$ with $w<1/9$. We have set $w=0$. }
\label{B2SF3a}
\end{figure}

\begin{figure}[tbh]
\includegraphics[width=16.5cm]{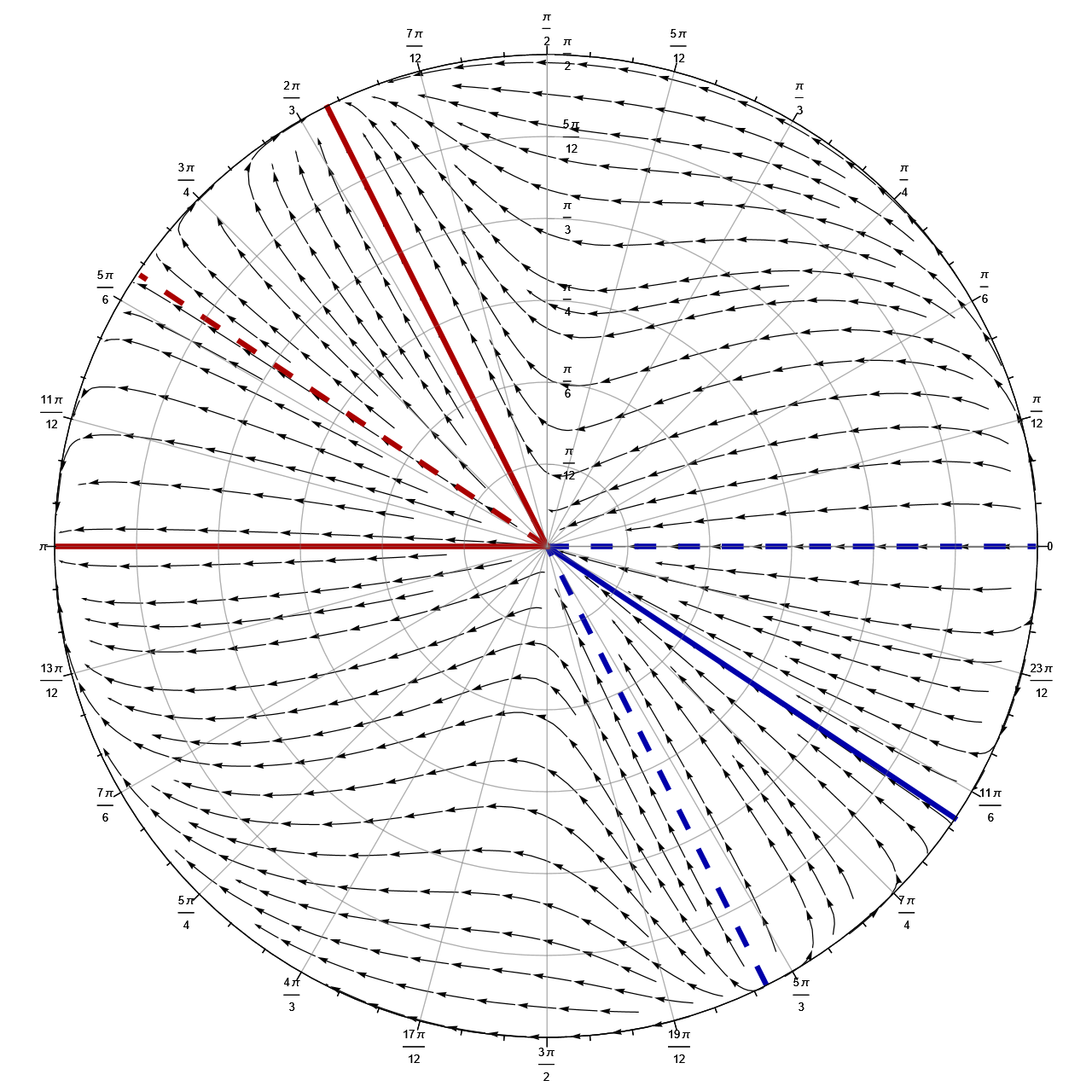}
\caption{Phase diagram for the single fluid in Branch 2 for the special case $\epsilon=3$ with $w>1/9$. We have set $w=1/3$.}
\label{B2SF3b}
\end{figure}

As discussed in \ref{subsec:pheno}, we now identify the fixed points of the system, and compute the Jacobi matrix at each point and its eigenvalues in order to determine their stability. We find the following fixed points:
\begin{enumerate}
\item
For $w=-1$, we find the fixed line
\begin{equation}
K=0,
\end{equation}
for which the energy density reduces to
\begin{equation}
\rho=\frac{3H^{2}}{\kappa^{2}},
\end{equation}
which is a non-negative quantity. The Jacobi matrix at this point is given by
\begin{equation}
J=\left(
\begin{array}{cc}
 0 & \frac{5 H \epsilon }{4} \\
0 & -\frac{5 H  }{2} \\
\end{array}
\right),
\end{equation}
with eigenvalues $\left\{-\frac{5}{2}  H,0\right\}$. This implies that this point is an attractor for $H>0$ or a repeller for $H<0$. The effective barotropic index at this point is $w_{\lambda}=-1/6$.
\item
For $w=-1$, we also find the line
\begin{equation}
K=-2H,
\end{equation}
for which the energy density takes the form
\begin{equation}
\rho=(1+\epsilon)\frac{3H^{2}}{\kappa^{2}},
\end{equation}
which implies the constraint $\epsilon\ge-1$. The Jacobi matrix at this point is
\begin{equation}
J=\left(
\begin{array}{cc}
 -\frac{10 H \epsilon }{\epsilon +1} & -\frac{5 H \epsilon }{\epsilon +1} \\
 \frac{10 H (\epsilon -1)}{\epsilon +1} & \frac{5 H (\epsilon -1)}{\epsilon +1} \\
\end{array}
\right),
\end{equation}
with eigenvalues $\{0,-5 H\}$, assuming $\epsilon\ne -1$. Thus, it is an attractor for $H>0$ or a repeller for $H<0$.  The effective barotropic index is $w_{\lambda}=-1$.
\item
Finally, for $w=1/9$, we have the fixed line
\begin{equation}
H=0,
\end{equation}
for which the energy density reduces to
\begin{equation}
\rho=\frac{9K^{2}\epsilon}{4\kappa^2}.
\end{equation}
This expression implies the constraint $\epsilon>0$. The Jacobi matrix at this point reads
\begin{equation}
J=\left(
\begin{array}{cc}
 0 &  0\\
 -\frac{5}{3} K & 0 \\
\end{array}
\right)
\end{equation}
and has vanishing eigenvalues. In Figure \ref{pd1}, we provide the phase diagram of the system in the neighborhood of this point. We realize that the behavior corresponds to a saddle point since the flow on the one side is towards the line $H=0$, while on the other side it moves away from it. The effective barotropic index at this point is $w_{\lambda}=1/9$.
\end{enumerate}

In Table \ref{tableb2sf}, we summarize the fixed points for the second branch in the case of the single fluid.
\begin{table}[h!]
\centering
\resizebox{0.8\textwidth}{!}{
\begin{tabular}{|c|c|c|c|} \hline
$w, \epsilon$ & Fixed points & Behavior  & Effective barotropic index \\ \hline
$w=-1$ & $K=0$   & Attractor for $H > 0$, repeller for $H < 0$ & $w_{\lambda}=-1/6$   \\ \hline
$w=-1,\epsilon>-1$ & $K=-2H$ &  Attractor for $H > 0$, repeller for $H < 0$  & $w_{\lambda}=-1$  \\ \hline
$w=1/9,\epsilon>0$ & $H=0$  &  Saddle point  & $w_{\lambda}=1/9$ \\ \hline
\end{tabular} }
\caption{Fixed points for single fluid in Branch 2.}
\label{tableb2sf}
\end{table}

We then proceed with the angular fixed points, for which we find the following solutions:
\begin{enumerate}
\item
For $w=1/9$, all points of the phase space represent angular fixed points with vanishing eigenvalues. The effective barotropic index is $w_{\lambda}=1/9$.
\item
We find the angular fixed point
\begin{equation}
\label{b2sf1}
K=0,
\end{equation}
with energy density given by
\begin{equation}
\rho=\frac{3H^{2}}{\kappa^{2}}.
\end{equation}
The dynamical system reduces to
\begin{equation}
\dot{H}=-\frac{3}{2}(w+1) H^2 , \quad \dot{K}= 0.
\end{equation}
The Jacobi matrix at this point is
\begin{equation}
J=\left(
\begin{array}{cc}
 0 &  0 \\
0 &  \frac{1}{4} (9 w-1)H \\
\end{array}
\right),
\end{equation}
with eigenvalues $\left\{\frac{1}{4} (9 w-1)H,0 \right\}$. Thus, for $H>0$ it is an attractor if $w<1/9$ or a repeller if $w>1/9$ and vice versa for $H<0$. The effective barotropic index is $w_{\lambda}=\frac{1}{12} (3 w+1)$.
\item
For $\epsilon\ne -1$, we also find the point
\begin{equation}
\label{b2sf2}
K=-2H,
\end{equation}
with energy density
\begin{equation}
\rho=(1+\epsilon)\frac{3H^{2}}{\kappa^{2}},
\end{equation}
which implies $\epsilon>-1$.  The dynamical system reduces to
\begin{equation}
\dot{H}=-\frac{3}{2}(w+1) H^2 , \quad \dot{K}= 3 (w+1)H^2.
\end{equation}
The Jacobi matrix is
\begin{equation}
J=\left(
\begin{array}{cc}
 \frac{2}{5} (9 w-1)H & \frac{1}{5} (9 w-1)H\\
\frac{1}{5} (9 w-1)H&\frac{1}{10} (9 w-1)H \\
\end{array}
\right),
\end{equation}
with eigenvalues $\{\frac{1}{2} (9 w-1)H,0\}$.  Thus, for $H>0$ and $w<1/9$ or $H<0$ and $w>1/9$ it is an attractor, while for $H>0$ and $w>1/9$ or $H<0$ and $w<1/9$ it is a repeller.  The effective barotropic index is $w_{\lambda}=w$.
\item
The last angular fixed point is
\begin{equation}
\label{b2sf3}
\quad K=\frac{2H}{3}\left(\frac{\pm\sqrt{\epsilon(\epsilon-3)}}{\epsilon}-1\right),
\end{equation}
so that it only occurs for \(\epsilon\ge 3\) or \(\epsilon<0\), and it has vanishing energy density $\rho=0$. The dynamical system at this point takes the form
\begin{equation}
\dot{H}=-\frac{5}{3} H^2,\quad \dot{K}= \frac{10 H^2}{9 \epsilon } (\epsilon\pm\sqrt{(\epsilon -3) \epsilon } ).
\end{equation}
The Jacobi matrix at this point reads
\begin{equation}
J=\left(
\begin{array}{cc}
 -\frac{4 H(9 w-1) \left(\epsilon  \left(2 \epsilon -2 \sqrt{(\epsilon -3) \epsilon }-3\right)+4\right)}{75 \epsilon ^2-72 \epsilon +48} & \frac{2 H(9 w-1) \left(\epsilon  \left(-3 \epsilon +3 \sqrt{(\epsilon -3) \epsilon }-4\right)-4 \sqrt{(\epsilon -3) \epsilon }\right)}{75 \epsilon ^2-72 \epsilon +48} \\
 \frac{2 H(9 w-1) \left(\epsilon  \left(-3 \epsilon +3 \sqrt{(\epsilon -3) \epsilon }-4\right)-4 \sqrt{(\epsilon -3) \epsilon }\right)}{75 \epsilon ^2-72 \epsilon +48} & -\frac{H(9 w-1) \epsilon  \left(17 \epsilon +8 \sqrt{(\epsilon -3) \epsilon }-12\right)}{75 \epsilon ^2-72 \epsilon +48}
\end{array}
\right),
\end{equation}
with eigenvalues
$\{0,\frac{1}{3} (1-9  w)H\}$. Thus, for $H>0$ and $w>1/9$ or $H<0$ and $w<1/9$ it is an attractor, while for $H>0$ and $w<1/9$ or $H<0$ and $w>1/9$ it is a repeller.  The effective barotropic index at this point is $w_{\lambda}=1/9$.
\end{enumerate}
In Table \ref{tableb2sfa}, we summarize the angular fixed points for the second branch in the case of single fluid. In order to better understand the cosmological dynamics, we can visualize them using phase diagrams. The method we apply in order to construct the phase diagrams depends on the dimensions of the system. In the case of single fluid, the dynamical system is two-dimensional and thus, we are able to visualize the whole phase space. We express the variables in polar coordinates as follows
\begin{equation}
\label{polar}
H=\tan\theta \cos\phi, \quad K=\tan\theta \sin\phi,
\end{equation}
where $0\le\phi\le 2\pi$ and $0\le\theta<\pi/2$. Considering the analysis of the system, we identify four ranges of the parameter $\epsilon$ that affect the dynamics in different ways. The dynamics are also affected by the value of the parameter $w$ and there are two cases which we have to explore, one for $w>1/9$ and one for $w<1/9$. We provide a representative phase diagram for each case. In these diagrams, the black lines represent the singularities of the system while the colorful lines correspond to the angular fixed points. Solid lines denote attractors and future singularities, while dashed lines denote repellers and past singularities. Red lines correspond to $\dot{\theta}<0$ for flow away from the origin, while blue lines correspond $\dot{\theta}>0$ for flow towards the origin. Note that the origin always represents a saddle point. These lines separate the phase space into areas of different dynamics. We discuss the following cases.
\begin{enumerate}
\item We start with the case $\epsilon<-1$ which is represented by $\epsilon=-2$ in Figures \ref{B2SF-2a} and \ref{B2SF-2b}. We identify the angular fixed points \eqref{b2sf1} and \eqref{b2sf3}. The existence and location of the first point does not depend on the value of $\epsilon$ while this is not the case for the second one. We also take into account the special cases $\epsilon=-3$ and $\epsilon=-1$ and we present the corresponding phase diagrams in Figures \ref{B2SF-3a}, \ref{B2SF-3b} and \ref{B2SF-1a}, \ref{B2SF-1b} respectively. We remind that the system is not singular for $\epsilon=-1$.
\item We now focus on the case $-1<\epsilon<0$ which is represented by $\epsilon=-1/2$ in Figure \ref{B2SF-05a} and \ref{B2SF-05b}. In this case, we find only the points \eqref{b2sf1} and \eqref{b2sf2} whose location is independent of $\epsilon$.
\item Another interesting case is $0<\epsilon<3$ which is represented by $\epsilon=1$ in Figure \ref{B2SF1a} and \ref{B2SF1b}. We identify the same fixed points as previously. There is also a bounce for $w<1/9$ or a turnaround for $w>1/9$.
\item The last case is $\epsilon>3$ which is represented by $\epsilon=4$ in Figures \ref{B2SF4a} and \ref{B2SF4b}. We identify all the angular fixed points \eqref{b2sf1}, \eqref{b2sf2} and \eqref{b2sf3}. We also present the phase diagrams for the special case $\epsilon=3$ in Figures \ref{B2SF3a} and \ref{B2SF3b}. We note that the system is not singular for $\epsilon=3$ while the fixed points \eqref{b2sf3} with upper and lower sign coincide in this case.  We identify a bounce for $w<1/9$ or a turnaround for $w>1/9$ for all cases.
\end{enumerate}

\begin{table}[h!]
	\centering
	\resizebox{1\textwidth}{!}{
		\begin{tabular}{|c|c|c|c|}
			\hline
			$w,\epsilon$ & Angular fixed points & Behavior & Effective barotropic index \\
			\hline

			\makecell{$w=1/9$}
			& \makecell{all points}
			& \makecell{Saddle point}
			& \makecell{$w_{\lambda}=1/9$} \\
			\hline

			\makecell{$w,\epsilon\in\mathbb{R}$}
			& \makecell{$K=0$}
			& \makecell[c]{Attractor for $H>0$ and $w<1/9$ or $H<0$ and $w>1/9$,\\
				repeller for $H>0$ and $w>1/9$ or $H<0$ and $w<1/9$}
			& \makecell{$w_{\lambda}=\frac{1}{12}(3w+1)$} \\
			\hline

			\makecell{$\epsilon>-1$}
			& \makecell{$K=-2H$}
			& \makecell[c]{Attractor for $H>0$ and $w<1/9$ or $H<0$ and $w>1/9$,\\
				repeller for $H>0$ and $w>1/9$ or $H<0$ and $w<1/9$}
			& \makecell{$w_{\lambda}=w$} \\
			\hline

			\makecell{$\epsilon\geq3$ or $\epsilon<0$}
			& \makecell{$K=\frac{2H}{3}\left(\frac{\pm\sqrt{\epsilon(\epsilon-3)}}{\epsilon}-1\right)$}
			& \makecell[c]{Attractor for $H>0$ and $w>1/9$ or $H<0$ and $w<1/9$,\\
				repeller for $H>0$ and $w<1/9$ or $H<0$ and $w>1/9$}
			& \makecell{$w_{\lambda}=1/9$} \\
			\hline

		\end{tabular}
	}
	\caption{Angular fixed points for the single-fluid model in Branch 2.}
	\label{tableb2sfa}
\end{table}

\subsubsection{Dust and Radiation}
If we substitute \eqref{rho2} and \eqref{drho2} into the continuity equation \eqref{CE2}, we obtain an expression that involves only the variables $H,K,X$ and their derivatives. If we combine it with \eqref{B2SF3}, the dynamical system takes the following form
\begin{subequations}
\begin{align}
\dot{H}&= -\frac{K \epsilon  \left(8 H^2+X (4 H+3 K)^2-8 H K-3 K^2\right)+4 H^2 (X+3) (4 H+3 K)}{8 (4 H+K (\epsilon +3))}, \\
\dot{K}&= \frac{K \left(4 H^2 (X-7)+4 H K ((X-2) \epsilon -5)+K^2 (3 X-1) \epsilon \right)}{4 (4 H+K (\epsilon +3))}, \\
\dot{X}&= H (X-1) X.
\end{align}
\end{subequations}
Similarly to the single fluid case, we also find that this system is integrable; we find that
\begin{equation}
Y(H,K,X)=-3 \ln \left(\frac{8 \epsilon H K+6 \epsilon K^2+8 H^2}{H^2+K^2}\right)+4 \ln \left(\frac{K}{\sqrt{H^2+K^2}}\right)+2 \ln \left(\frac{2 H+K}{\sqrt{H^2+K^2}}\right)-2 \ln (1-X)-\ln X
\end{equation}
is constant along each trajectory. Note that for full integrability we would need to specify another function, since this system is three-dimensional. However, for our purpose of displaying the projective trajectories later, this function \(Y\) will turn out to be sufficient, as it is 0-homogeneous in \((H, K)\).

As we discussed previously, a sudden singularity occurs at $4H+(\epsilon+3)K=0$. We can approximate $\dot{H}$ and $\dot{K}$ around the singular point as
\begin{subequations}
\begin{align}
\dot{H}&\approx\frac{ H_0^3 (3 X-1) (\epsilon -3) \epsilon  (\epsilon +1)}{2(\epsilon +3)^3}(H-H_{0})^{-1}, \\
\dot{K}&\approx- \frac{ K_0^3 (3 X-1) (\epsilon -3) (\epsilon +1)}{16(\epsilon+3)}(K-K_{0})^{-1}.
\end{align}
\end{subequations}
Comparing with \eqref{sing}, we conclude that $k=-1/2$ and we confirm that it describes a sudden singularity. We can also approximate $H$ and $K$ as functions of time around the singularity as follows
\begin{subequations}
\begin{align}
H(t)&\approx H_0+a|t-t_0|^{1/2}, \\
K(t)&\approx K_0+b|t-t_0|^{1/2},
\end{align}
\end{subequations}
where
\begin{subequations}
\begin{align}
a&=\sqrt{\frac{ H_0^3 (1-3 X) (\epsilon -3) \epsilon  (\epsilon +1)}{(\epsilon +3)^3}},\\
b&=\sqrt{ \frac{ K_0^3 (3 X-1) (\epsilon -3) (\epsilon +1)}{8(\epsilon+3)}}.
\end{align}
\end{subequations}
We also need to investigate the following special cases:
\begin{enumerate}
\item
As noted before, the case $\epsilon=0$ represents the GR dynamics.
\item
For $\epsilon=-1$, the system reduces to
\begin{subequations}
\begin{align}
\dot{H}&= \frac{1}{16} \left(-8 H^2 (X+3)+2 H K (3 X-1)+3 K^2 (3 X-1)\right),\\
\dot{K}&= \frac{1}{8} K (2 H (X-7)-3 K X+K),
\end{align}
\end{subequations}
and it is not singular.
\item
For $\epsilon=3$, the system takes the form
\begin{subequations}
\begin{align}
\dot{H}&= \frac{1}{16} \left(-8 H^2 (X+3)+6 H K (1-3 X)+3 K^2 (1-3 X)\right),\\
\dot{K}&= \frac{1}{8} K (2 H (X-7)+K (3 X-1))
\end{align}
\end{subequations}
and thus, it is not singular.
\item
For $\epsilon=-3$, the system reduces to
\begin{subequations}
\begin{align}
\dot{H}&= \frac{1}{32} \left(-16 H^2 (X+3)+\frac{9 K^3 (3 X-1)}{H}+12 H K (3 X-1)+24 K^2 (3 X-1)\right), \\
\dot{K}&= \frac{K \left(4 H^2 (X-7)+4 H K (1-3 \text{X})+3 K^2 (1-3 X)\right)}{16 H}.
\end{align}
\end{subequations}
It is easy to show that a sudden singularity appears in this case too.
\item
For $X=1/3$, the system reads
\begin{subequations}
\begin{align}
\dot{H}&= -\frac{5}{3}  H^2,\\
\dot{K}&= -\frac{5}{3}  H K
\end{align}
\end{subequations}
which implies that the system is not singular at $X=1/3$.
\end{enumerate}
In order to identify bounces or turnarounds, we study the behavior of $\dot{H}$ at $H=0$. We get
\begin{equation}
\dot{H}=-\frac{3 K^2 \epsilon (3X-1) }{8 (\epsilon +3)}.
\end{equation}
Taking into account the condition $\rho\ge 0$ too, we conclude that the occurence of bounces or turnarounds requires $\epsilon>0$. A bounce occurs for $X<1/3$ while a turnaround occurs for $X>1/3$.

The effective barotropic index can be expressed as
\begin{equation}
w_{\lambda}=\frac{4 H^2 (X+1)+4 H K (X \epsilon +2)+3 K^2 (X \epsilon +1)}{3 (4 H+3 K) (4 H+K (\epsilon +3))}.
\end{equation}
Thus, at a bounce or turnaround point, it takes the form
\begin{equation}
w_{\lambda}=\frac{X \epsilon +1}{3 \epsilon +9}.
\end{equation}

In order to determine the fixed points, we solve the system for $\dot{H}=\dot{K}=\dot{X}=0$. The only fixed points of the system are given by the line
\begin{equation}
\label{B2AF0}
H=0,\quad X=1/3,
\end{equation}
for $\epsilon\ne -3$ and with energy density
\begin{equation}
\rho=\frac{9\epsilon K^2 }{4\kappa^2},
\end{equation}
which implies that these fixed points exist only for $\epsilon>0$. The Jacobi matrix at this point is given by
\begin{equation}
J=\left(
\begin{array}{ccc}
0 & 0 & -\frac{9 \epsilon }{8 (\epsilon +3)} \\
-\frac{5}{3}  K & 0 & \frac{3 \epsilon K^2  }{4 (\epsilon +3)} \\
 -\frac{2}{9|K|} & 0 & 0 \\
\end{array}
\right),
\end{equation}
with the eigenvalues $\{0,-\frac{1}{2} K \sqrt{\frac{\epsilon }{\epsilon +3}},\frac{1}{2} K \sqrt{\frac{\epsilon }{\epsilon +3}}\}$. Thus, it describes a saddle point. The effective barotropic index is $w_{\lambda}=1/9$.

\begin{figure}[tbh]
\includegraphics[width=16.5cm]{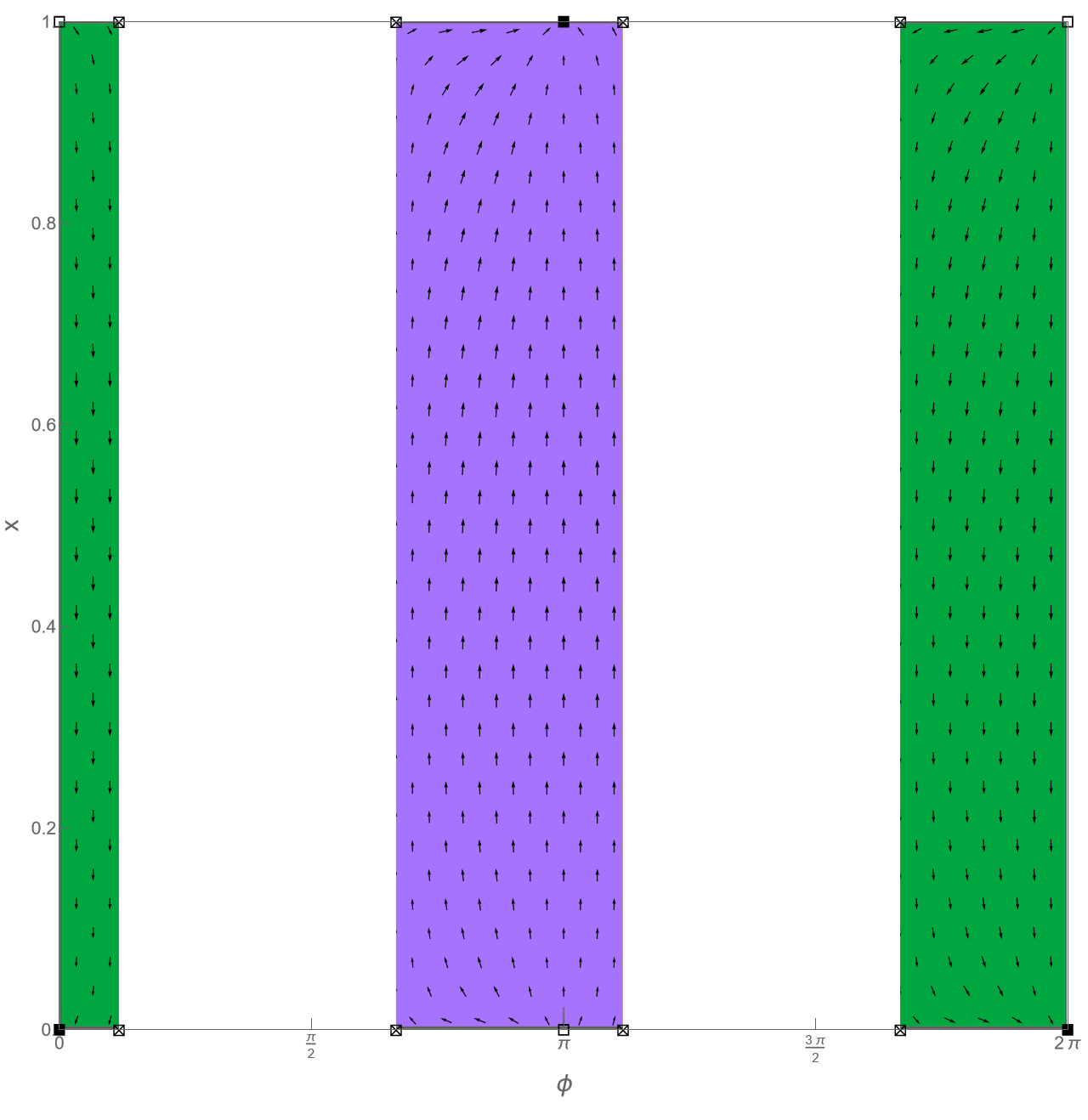}
\caption{Phase diagram for dust and radiation in Branch 2 for the case $\epsilon=-2$. }
\label{B2E-2}
\end{figure}

\begin{figure}[tbh]
\includegraphics[width=16.5cm]{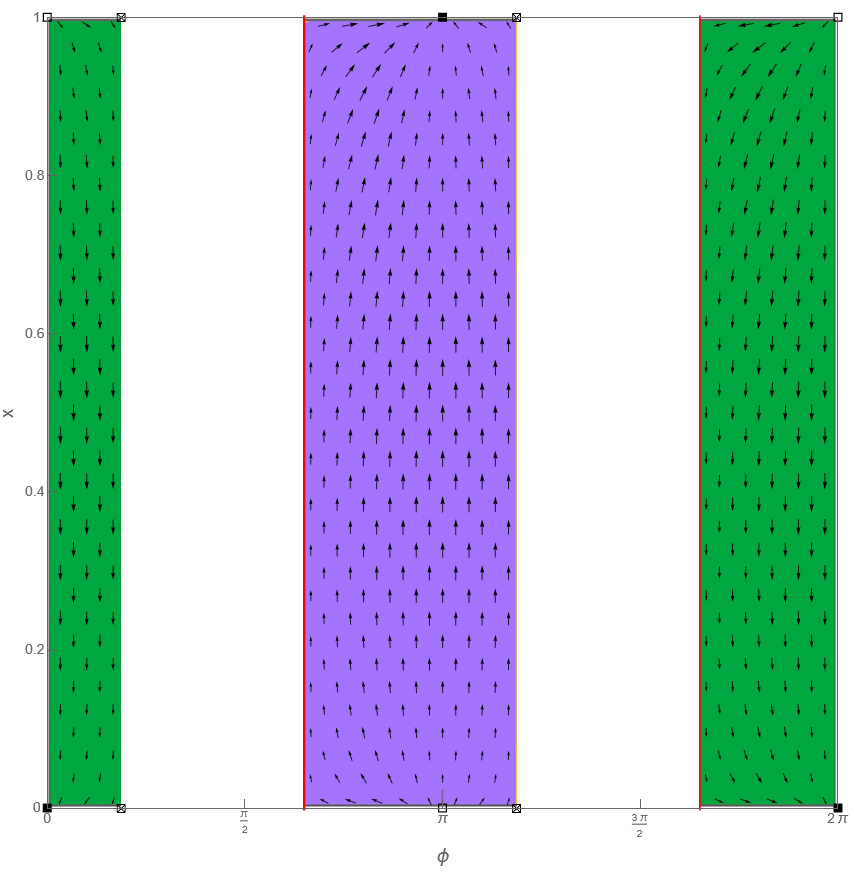}
\caption{Phase diagram for dust and radiation in Branch 2 for the case $\epsilon=-1$. }
\label{B2E-1}
\end{figure}

\begin{figure}[tbh]
\includegraphics[width=16.5cm]{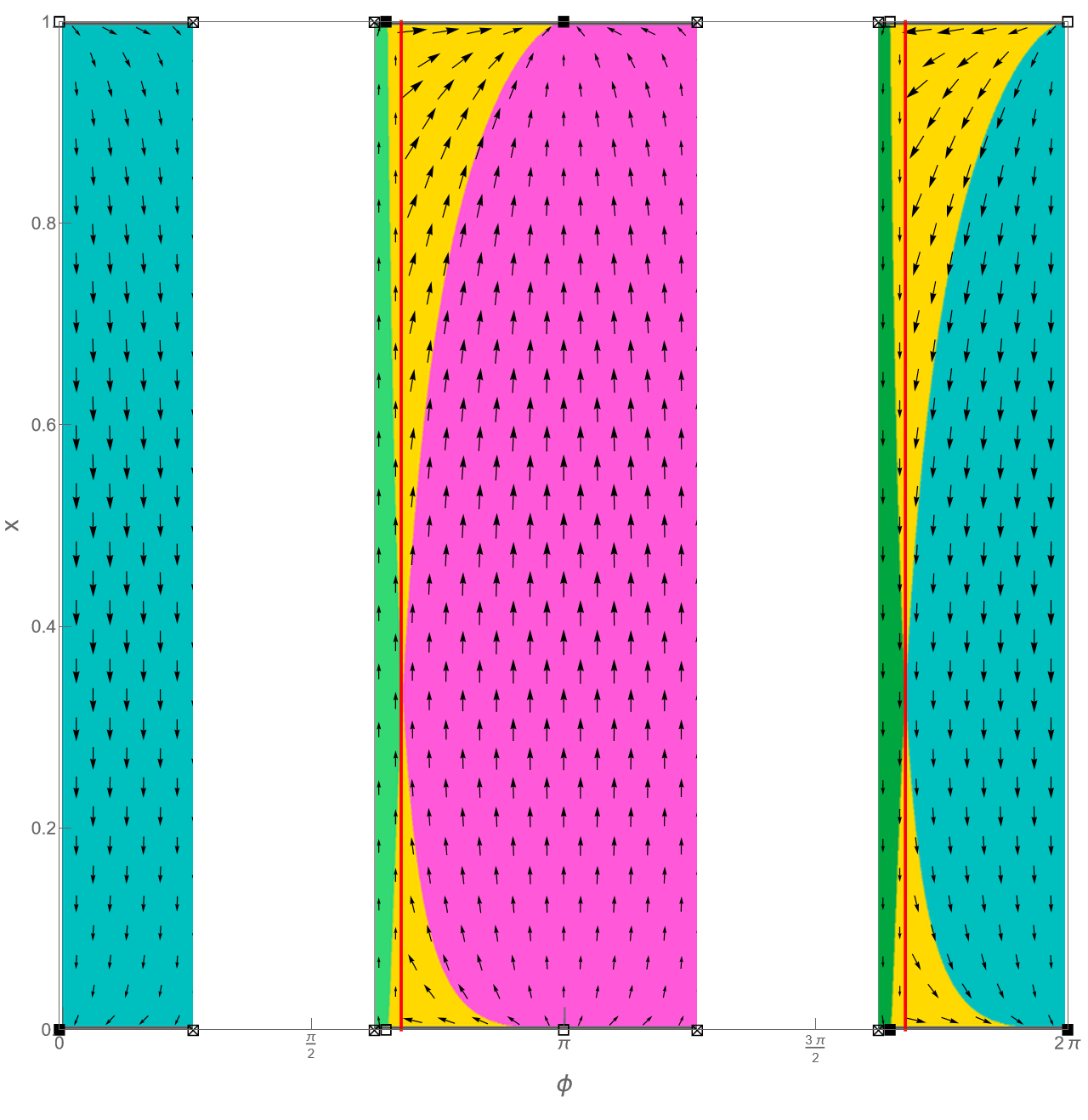}
\caption{Phase diagram for dust and radiation in Branch 2 for the case $\epsilon=-1/2$. }
\label{B2E-05}
\end{figure}

\begin{figure}[tbh]
\includegraphics[width=16.5cm]{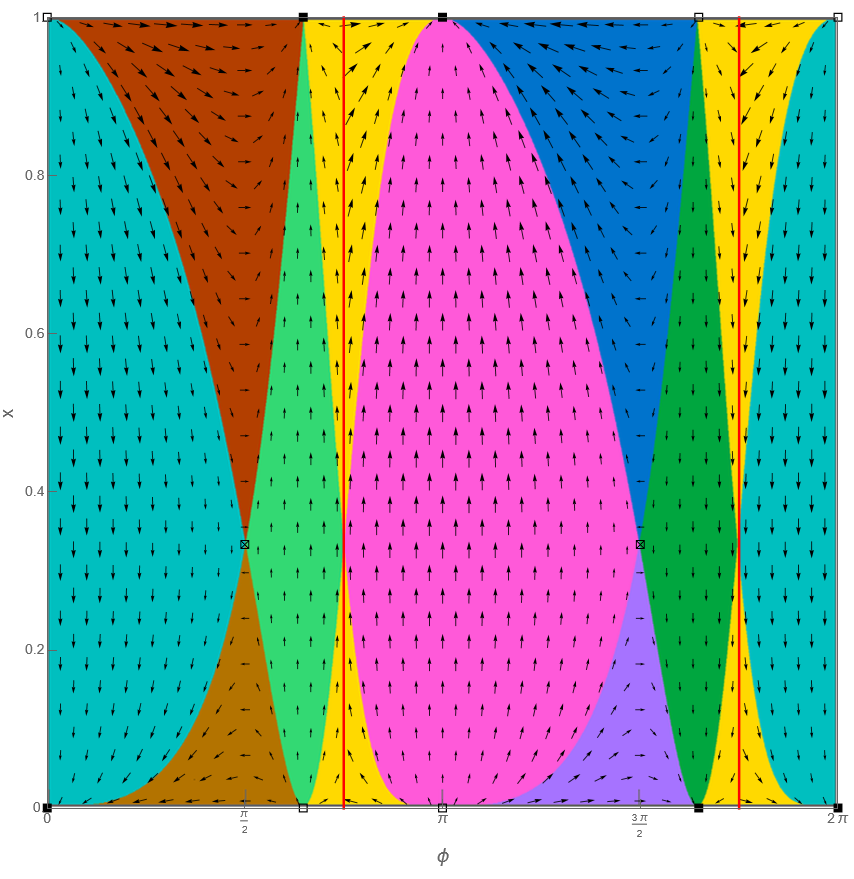}
\caption{Phase diagram for dust and radiation in Branch 2 for the case $\epsilon=1$. }
\label{B2E1}
\end{figure}

\begin{figure}[tbh]
\includegraphics[width=16.5cm]{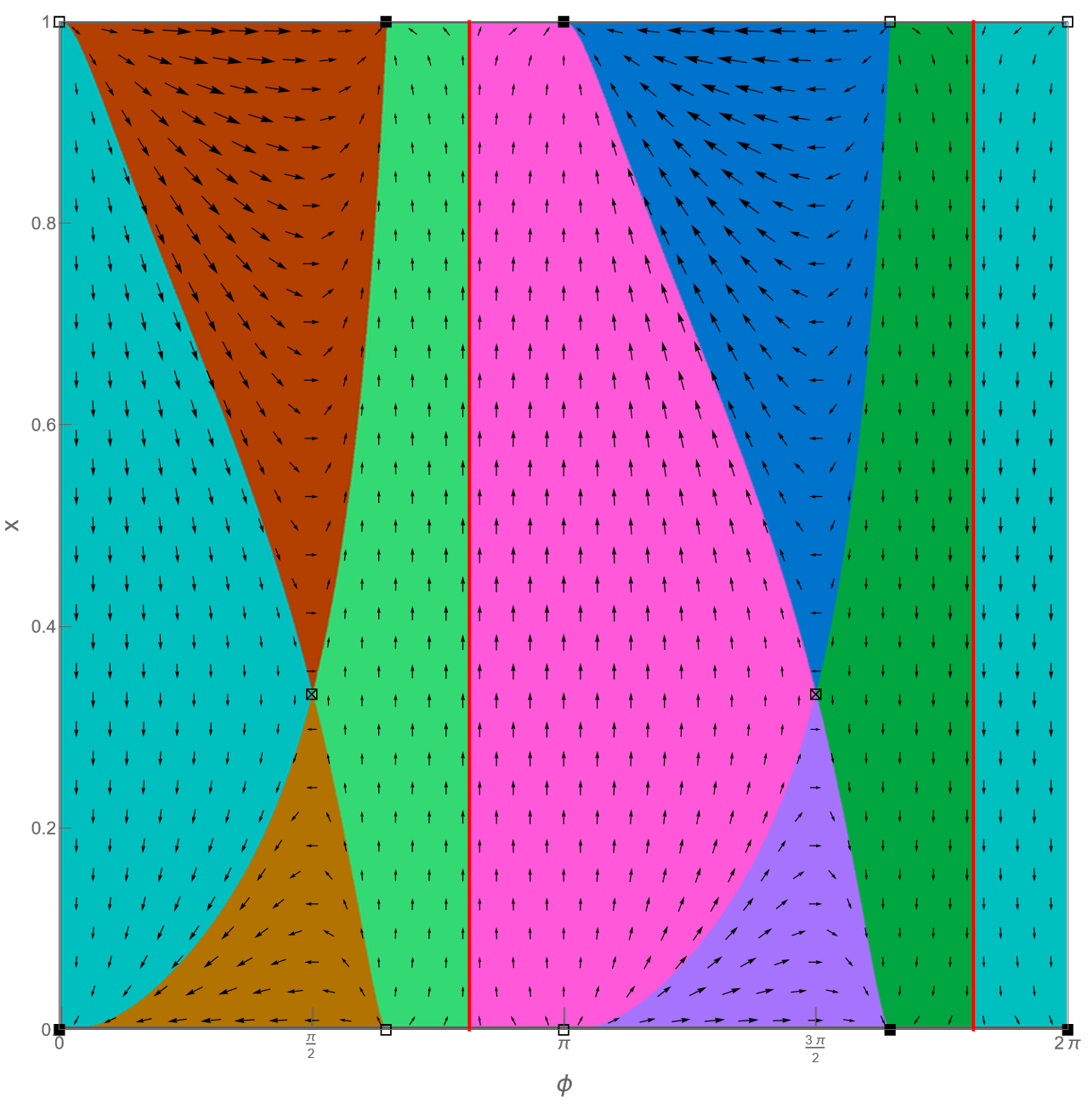}
\caption{Phase diagram for dust and radiation in Branch 2 for the case $\epsilon=3$. }
\label{B2E3}
\end{figure}

\begin{figure}[tbh]
\includegraphics[width=16.5cm]{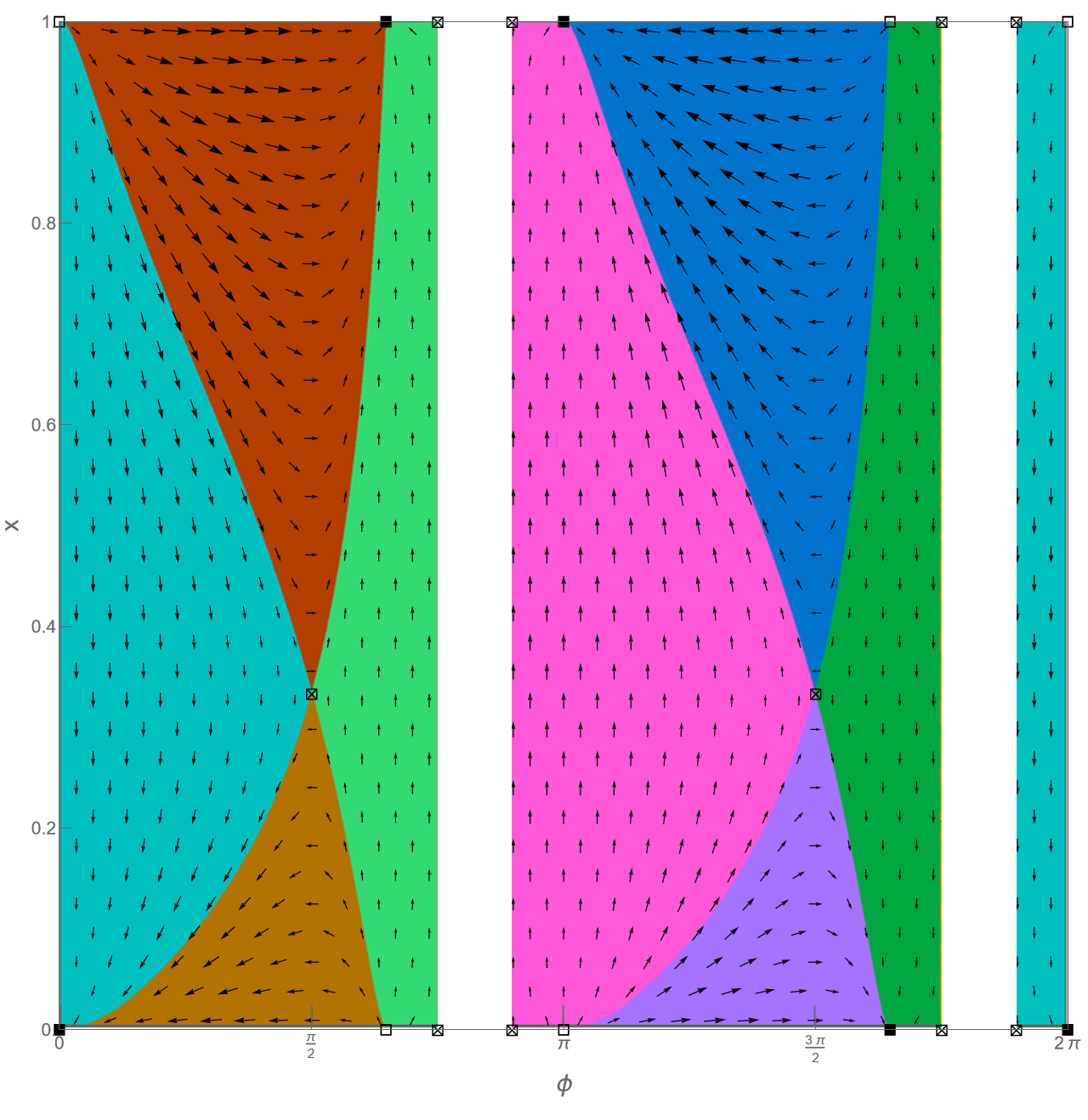}
\caption{Phase diagram for dust and radiation in Branch 2 for the case $\epsilon=4$. }
\label{B2E4}
\end{figure}

In order to determine the angular fixed points, we have to solve the following system of equations
\begin{equation}
\dot{H}K-\dot{K}H=0, \quad \dot{X}=0.
\end{equation}
We find the following solutions:
\begin{enumerate}
\item
The fixed line found previously is also an angular fixed point.
\item
We find the angular fixed point
\begin{equation}
\label{B2AF1}
K=-2H, \quad X=0,
\end{equation}
with energy density
\begin{equation}
\rho=\frac{3 H^2 (\epsilon +1)}{\kappa ^2},
\end{equation}
which implies the constraint $\epsilon\ge-1$. The dynamical system takes the form
\begin{equation}
\dot{H}= -\frac{3}{2} H^2,\quad \dot{K}= 3 H^2.
\end{equation}
The Jacobi matrix at this point reads
\begin{equation}
J=\left(
\begin{array}{ccc}
 -\frac{2}{25H}  & -\frac{1}{25H} & 0 \\
 -\frac{1}{25H} & -\frac{1}{50H} & 0 \\
 0 & 0 & -\frac{H}{\sqrt{5}|H|}\\
\end{array}
\right),
\end{equation}
with eigenvalues $\left\{0,-\frac{H}{\sqrt{5}|H|},-\frac{1}{10H}\right\}$. Thus, it is an attractor for $H>0$ or a repeller for $H<0$. The effective barotropic index is $w_{\lambda}=0$ which corresponds to dust.
\item
We also find the point
\begin{equation}
\label{B2AF2}
K=-2H,\quad X=1,
\end{equation}
with energy density
\begin{equation}
\rho=\frac{3 H^2 (\epsilon +1)}{\kappa ^2},
\end{equation}
which implies the constraint $\epsilon\ge-1$. The system reduces to
\begin{equation}
\dot{H}= -2 H^2,\quad \dot{K}= 4 H^2.
\end{equation}
The Jacobi matrix is given by
\begin{equation}
J=\left(
\begin{array}{ccc}
\frac{4}{25H}  & \frac{2}{25H} & 0 \\
 \frac{2}{25H} & \frac{1}{25H} & 0 \\
 0 & 0 & \frac{H}{\sqrt{5}|H|}\\
\end{array}
\right),
\end{equation}
with eigenvalues $\left\{0,\frac{H}{\sqrt{5}|H|},\frac{1}{5H}\right\}$. Thus, it is an attractor for $H<0$ or an repeller for $H>0$. The effective barotropic index is $w_{\lambda}=1/3$ which represents radiation.
\item
We identify the angular fixed point
\begin{equation}
\label{B2AF3}
K=0, \quad X=0,
\end{equation}
with energy density
\begin{equation}
\rho=\frac{3H^2}{\kappa^2}.
\end{equation}
The system at this point is described by
\begin{equation}
\dot{H}= -\frac{3}{2} H^2,\quad \dot{K}= 0.
\end{equation}
The Jacobi matrix is
\begin{equation}
J=\left(
\begin{array}{ccc}
 0 & 0 & 0 \\
 0 & -\frac{1}{4H} & 0 \\
 0 & 0 & -\frac{H}{|H|} \\
\end{array}
\right),
\end{equation}
with eigenvalues $\{ 0,-\frac{H}{|H|},-\frac{1}{4H}\}$. Thus, it is an attractor for $H>0$ or a repeller for $H<0$. The effective barotropic index at this point is $w_{\lambda}=1/12$.\\
\item
We find the point
\begin{equation}
\label{B2AF4}
K=0, \quad X=1,
\end{equation}
with energy density
\begin{equation}
\rho=\frac{3 H^2}{\kappa^2}.
\end{equation}
The system takes the form
\begin{equation}
\dot{H}= -2 H^2,\quad \dot{K}= 0.
\end{equation}
The Jacobi matrix reads
\begin{equation}
J=\left(
\begin{array}{ccc}
 0 & 0 & 0 \\
 0 & \frac{1}{2H} & 0 \\
 0 & 0 & \frac{H}{|H|} \\
\end{array}
\right),
\end{equation}
with eigenvalues $\left\{0,\frac{H}{|H|},\frac{1}{2H}\right\}$. Thus, it is an attractor for $H<0$ or a repeller for $H>0$. The effective barotropic index is $w_{\lambda}=1/6$.
\item
We also have the points
\begin{equation}
\label{B2AF5}
K=-\frac{2H}{3}\frac{\epsilon\pm\sqrt{\epsilon(\epsilon-3)}}{\epsilon}, \quad X=0,
\end{equation}
which exist only for \(\epsilon>3\) or \(\epsilon<0\), with vanishing energy density $\rho=0$. The system is described by
\begin{equation}
\dot{H}=-\frac{5}{3}  H^2, \quad \dot{K}= \frac{10 H^2 \left(\epsilon \pm\sqrt{(\epsilon -3) \epsilon }\right)}{9 \epsilon }.
\end{equation}
The eigenvalues of the Jacobi matrix at this point are $\{0,-\frac{3 H}{|H|\sqrt{\frac{ \left(17 \epsilon \mp 8 \sqrt{(\epsilon -3) \epsilon }-12\right)}{\epsilon }}},-\frac{3 \epsilon }{-17 H \epsilon \pm 8 H \sqrt{(\epsilon -3) \epsilon }+12 H}\}$ and it is easy to check that it represents a saddle point. The effective barotropic index is $w_{\lambda}=1/9$.\\
\item
Finally, we find the angular fixed points
\begin{equation}
\label{B2AF6}
K=-\frac{2H}{3}\frac{\epsilon\pm\sqrt{\epsilon(\epsilon-3)}}{\epsilon}, \quad X=1,
\end{equation}
where again we require \(\epsilon>3\) or \(\epsilon<0\), and which also exhibit vanishing energy density $\rho=0$. The system is described by
\begin{equation}
\dot{H}=-\frac{5}{3}  H^2, \quad \dot{K}= \frac{10 H^2 \left(\epsilon \pm\sqrt{(\epsilon -3) \epsilon }\right)}{9 \epsilon }.
\end{equation}
The eigenvalues of the Jacobi matrix at this point are $\{0,\frac{3 H}{|H|\sqrt{\frac{ \left(17 \epsilon \mp8 \sqrt{(\epsilon -3) \epsilon }-12\right)}{\epsilon }}},\frac{6 \epsilon }{-17 H \epsilon \pm 8 H \sqrt{(\epsilon -3) \epsilon }+12 H}\}$ which imply a saddle point. The effective barotropic index is $w_{\lambda}=1/9$.\\
\end{enumerate}

\begin{table}[h!]
	\centering
	\begin{adjustbox}{max width=\textwidth}
		\begin{tabular}{|c|c|c|c|}
			\hline
			$w,\epsilon$ & Angular fixed points & Behavior & Effective barotropic index \\
			\hline

			\makecell{$\epsilon>0$}
			& \makecell{$H=0,\;X=1/3$}
			& \makecell{Saddle point}
			& \makecell{$w_{\lambda}=1/9$} \\
			\hline

			\makecell{$\epsilon,w\in\mathbb{R}$}
			& \makecell{$K=0,\;X=0$}
			& \makecell{Attractor for $H>0$,\\ repeller for $H<0$}
			& \makecell{$w_{\lambda}=1/12$} \\
			\hline

			\makecell{$\epsilon,w\in\mathbb{R}$}
			& \makecell{$K=0,\;X=1$}
			& \makecell{Repeller for $H>0$,\\ attractor for $H<0$}
			& \makecell{$w_{\lambda}=1/6$} \\
			\hline

			\makecell{$\epsilon\geq-1$}
			& \makecell{$K=-2H,\;X=0$}
			& \makecell{Attractor for $H>0$,\\ repeller for $H<0$}
			& \makecell{$w_{\lambda}=0$} \\
			\hline

			\makecell{$\epsilon\geq-1$}
			& \makecell{$K=-2H,\;X=1$}
			& \makecell{Repeller for $H>0$,\\ attractor for $H<0$}
			& \makecell{$w_{\lambda}=1/3$} \\
			\hline

			\makecell{$\epsilon<0$ or $\epsilon>3$}
			& \makecell{$K=-\frac{2H}{3}\frac{\epsilon\pm\sqrt{\epsilon(\epsilon-3)}}{\epsilon}$\\
				$X=0$}
			& \makecell{Saddle point}
			& \makecell{$w_{\lambda}=1/9$} \\
			\hline

			\makecell{$\epsilon<0$ or $\epsilon>3$}
			& \makecell{$K=-\frac{2H}{3}\frac{\epsilon\pm\sqrt{\epsilon(\epsilon-3)}}{\epsilon}$\\
				$X=1$}
			& \makecell{Saddle point}
			& \makecell{$w_{\lambda}=1/9$} \\
			\hline
		\end{tabular}
	\end{adjustbox}
	\caption{Angular fixed points for dust and radiation in Branch 2.}
	\label{tableb2mra}
\end{table}

In Table \ref{tableb2mra}, we summarize the angular fixed points for the second branch in the case of dust and radiation. Given the analysis of the system, we identify four ranges of the parameter $\epsilon$ that potentially affect the dynamics in different ways and we provide a representative phase diagram for each case. In order to visualize the angular dynamics of this three-dimensional system in a two-dimensional phase diagram, we introduce coordinates $(\theta,\phi,x)$, where
\begin{equation}
	\label{cyl}
	H=\tan\theta\cos\phi, \quad K=\tan\theta\sin\phi, \quad X=x\,,
\end{equation}
where $0\le\phi\le 2\pi$, $0\le\theta< \pi/2$ and $0\le x \le 1$. In these diagrams, the red vertical lines represent the singularity of the system, while the white areas account for the forbidden regions because of the condition $\rho\ge0$, which might depend on the value of $\epsilon$. The empty squares denote repellers, the filled squares denote attractors while the squares marked with a cross are saddle points. Since the left border \(\phi = 0\) is identified with the right border \(\phi = 2\pi\), fixed points on the border are displayed twice - once on each border - but represent the same point. Each colorful region represents trajectories with the same dynamical behavior. The separatrices, which split the space into these regions of different colors, have been created with backward and forward numerical integration of all the trajectories. The yellow areas correspond to trajectories that either start near the singularity or converge to the singularity. We discuss the following cases.
\begin{enumerate}
\item
We consider the case $\epsilon<-1$ which is represented by $\epsilon=-2$ in Figure \ref{B2E-2}. The angular fixed points \eqref{B2AF3} and  \eqref{B2AF4} exist for any value of $\epsilon$ and their location is independent of $\epsilon$. This is also the reason why the left and right regions have the same color. The existence and location of the saddle points \eqref{B2AF5} and  \eqref{B2AF6} depend on the value of $\epsilon$.  We note that no bounces or turnarounds occur because these points lie in the forbidden regions. We also emphasize that we have taken into account the special cases with $\epsilon=-3$ and $\epsilon=-1$. For $\epsilon=-3$, the dynamics of the system do not change qualitatively while for $\epsilon=-1$, we present the phase diagram in Figure \ref{B2E-1}. Although the system has similar dynamical behavior, it becomes singular at $\epsilon=-1$.
\item
We focus on the case $-1<\epsilon<0$ which is represented by $\epsilon=-1/2$ in Figure \ref{B2E-05}. Comparing with the previous case, we identify the same fixed points along with two additional pairs of attractor-repeller \eqref{B2AF1} and \eqref{B2AF2} whose location is independent of $\epsilon$. In this case, there are no bounces or turnarounds either.
\item
Another interesting case is $0<\epsilon<3$ which is represented by $\epsilon=1$ in Figure \ref{B2E1}. We identify the same pairs of attractors and repellers as previously but the only saddle points are now given by \eqref{B2AF0} which are always located at $x=1/3$. There are no saddles on the boundaries. We also provide the phase diagram for the special case with $\epsilon=3$ in Figure \ref{B2E3}. We find the same angular fixed points, but we notice that there are no trajectories starting near the singularity or reaching it. We also note that in that case, a bounce occurs for $X<1/3$ or a turnaround for $X>1/3$.
\item
The last case is $\epsilon>3$ which is represented by $\epsilon=4$ in Figure \ref{B2E4}. We identify the same angular fixed points as before along with the saddles \eqref{B2AF5} and \eqref{B2AF6} that reappear here. We notice that the singularity lies behind the forbidden areas while we identify the same bounces and turnarounds as in the previous case.
\end{enumerate}

\subsection{Branch 3}\label{ssec:type13}
We continue with the study of the third branch, which also deviates from the GR dynamics. The system is described by the following equations
\begin{subequations}
\begin{align}
\label{con3s}
3 H^2+3 H K \epsilon -\frac{3 K^2 \epsilon }{4}&=\kappa ^2 \rho, \\
-2 \dot{H}-3 H^2-\dot{K} \epsilon-\frac{3 K^2 \epsilon }{4}&=\kappa ^2 p.\label{B3}
\end{align}
\end{subequations}
As previously, we aim to eliminate the constraint equation. We solve \eqref{con3s} with respect to $\rho$
\begin{equation}
\label{rho3}
\rho=\frac{3}{4 \kappa ^2}(4 H^2+4 H K \epsilon -K^2 \epsilon),
\end{equation}
and we note that this expression should be non-negative. Differentiating this expression gives
\begin{equation}
\label{drho3}
\dot{\rho }= \frac{3}{2 \kappa ^2}(4 H \dot{H}+2 H \dot{K} \epsilon +2 K \dot{H} \epsilon -K \dot{K} \epsilon ).
\end{equation}

\subsubsection{Single Fluid}
Substituting \eqref{rho3} and \eqref{drho3} into the continuity equation \eqref{CE1}, we get an expression that involves only the variables $H,K$ and their derivatives. Combining this with $\eqref{B3}$, the system takes the following form
\begin{subequations}
\begin{align}
\label{con3}
\dot{H}&=\frac{3 \left(-4 H^2 (w+2 \epsilon +1)-4 H K (w-1) \epsilon +K^2 (w-1) \epsilon \right)}{8 (\epsilon +1)}, \\
\dot{K}&=\frac{3 K \epsilon  (K (w-1)-4 H w)-12 H (H (w-1)+K)}{4 (\epsilon +1)}.
\end{align}
\end{subequations}
As we have also seen in Branch 2, the resulting system is integrable, and we find a function
\begin{equation}
Y(H,K)=\ln \left(\frac{2 H (H (\epsilon +4)+4 K \epsilon )}{H^2+K^2}-2 \epsilon \right)-(w+1) \ln \frac{2 H-K}{\sqrt{H^2+K^2}}-\frac{w - 1}{2}\ln (H^2 + K^2)
\end{equation}
which is constant along trajectories, \(\dot{Y} = 0\), and helps in solving for trajectories later.

We further note that the system appears to be singular at $\epsilon=-1$. If we substitute this value into the original equations, we realize that there is no solution for $\epsilon=-1$ and the system remains undetermined. Thus, for our analysis we restrict to $\epsilon\ne -1$.

In order to investigate if bounces or turnarounds appear, we calculate $\dot{H}$ at $H=0$, which gives
\begin{equation}
\dot{H}=\frac{3 K^2 (w-1) \epsilon }{8 (\epsilon +1)}.
\end{equation}
We notice that the condition $\rho\ge 0$ implies that a bounce or turnaround may occur only for negative values of $\epsilon$. Thus, for $\epsilon<-1$  there is a bounce for $w>1$ or a turnaround for $w<1$, while in the range $-1<\epsilon<0$, a bounce occurs for $w<1$ or a turnaround for $w>1$.

The effective barotropic index for this system reads
\begin{equation}
w_{\lambda}=\frac{(w-1) (K-2 H)^2}{K (\epsilon +1) (4 H-K)}+w.
\end{equation}
At a bounce or turnaround point, it reduces to
\begin{equation}
w_{\lambda}=\frac{w \epsilon +1}{\epsilon +1}.
\end{equation}

\begin{figure}[tbh]
\includegraphics[width=8cm]{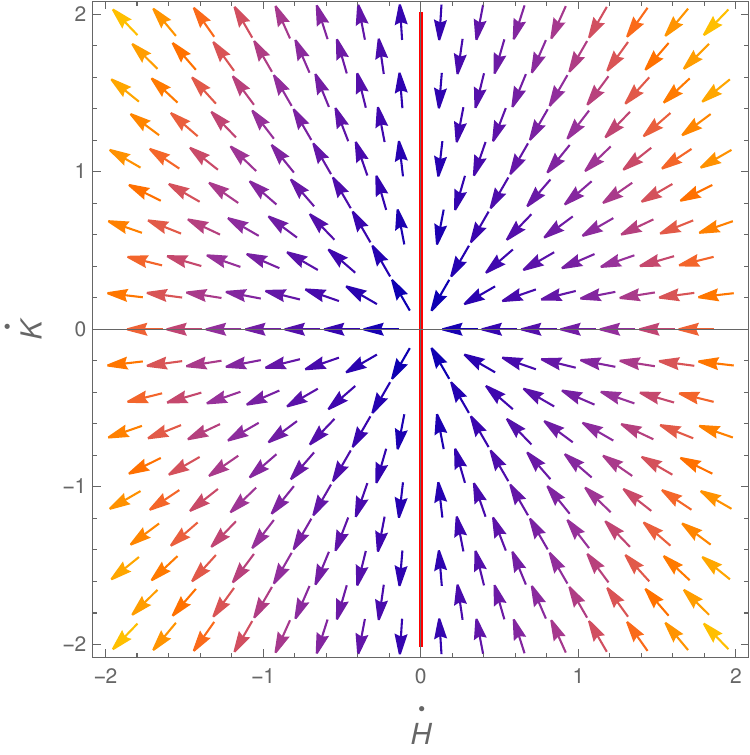}
\caption{Phase diagram around the fixed point $H=0$ with $w=1$ in the case of single fluid in Branch 3 for $\epsilon=1$. The red line represents the line $H=0$.}
\label{pd2}
\end{figure}

Next, we solve the fixed point conditions. We find the following solutions, including special cases for the parameters \(w\) and \(\epsilon\):
\begin{enumerate}
\item
For generic parameter values, we only find the trivial fixed point
\begin{equation}
H = K  = 0,
\end{equation}
which has vanishing eigenvalues.
\item
For $w=-1$, we find the fixed point
\begin{equation}
K = 2 H,
\end{equation}
with energy density
\begin{equation}
\rho=\frac{3 H^2 (\epsilon +1)}{\kappa ^2},
\end{equation}
which implies the constraint $\epsilon\ge -1$. The Jacobi matrix at this point reads
\begin{equation}
J=\left(
\begin{array}{cc}
 0 & 0 \\
 6 H & -3 H \\
\end{array}
\right),
\end{equation}
and has eigenvalues $\left\{-3H,0\right\}$. Thus, it is an attractor for $H>0$ or a repeller for $H<0$. The effective barotropic index at this fixed point is $w_{\lambda}=-1$.
\item
For $w=1$, we also have the fixed point
\begin{equation}
H = 0,
\end{equation}
with energy density
\begin{equation}
\rho=-\frac{3 K^2 \epsilon }{4 \kappa ^2}.
\end{equation}
This implies the constraint $\epsilon<0$. The Jacobi matrix is given by
\begin{equation}
J=\left(
\begin{array}{cc}
 0 & 0 \\
 -3K & 0 \\
\end{array}
\right)
\end{equation}
and has vanishing eigenvalues. In Figure \ref{pd2}, we construct the phase diagram of the system in the neighborhood of this fixed point. We realize that it represents a saddle point since the flow on the one side is towards the line $H=0$ while on the other side it moves away from it. The effective barotropic index is $w_{\lambda}=1$ which describes stiff fluid.
\end{enumerate}

In Table \ref{tableb3sf}, we summarize the fixed points for the single fluid case of the third branch.

\begin{table}[h!]
\centering
\resizebox{0.9\textwidth}{!}{
\begin{tabular}{|c|c|c|c|} \hline
$w, \epsilon$ & Fixed points & Behavior & Effective barotropic index \\ \hline
$w\in\mathbb{R}$ &$H=K=0$ & Trivial & -\\ \hline
$w=-1, \;\epsilon>-1$ & $K=2H$ & Attractor for $H>0$, repeller for $H<0$  & $w_{\lambda}=-1$\\ \hline
$w=1,\; \epsilon<0$ & $H=0$ &  Saddle point & $w_{\lambda}=1$  \\ \hline
\end{tabular} }
\caption{Fixed points in the case of single fluid for Branch 3. }
\label{tableb3sf}
\end{table}

\begin{figure}[tbh]
\includegraphics[width=16.5cm]{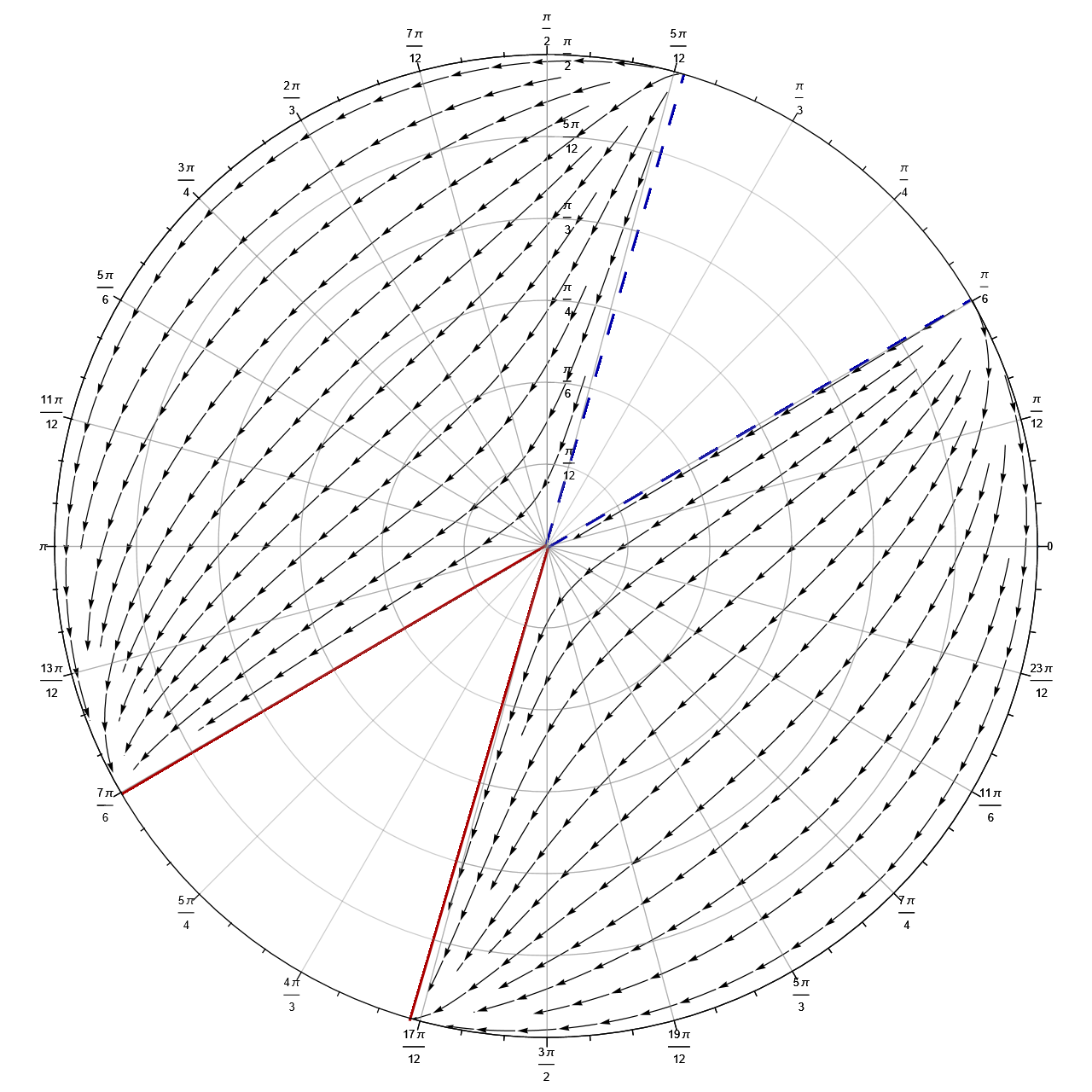}
\caption{Phase diagram for single fluid in Branch 3 for the case $\epsilon<-1$ and $w>1$. We have set $\epsilon=-2$ and $w=2$. }
\label{B3SF-2a}
\end{figure}

\begin{figure}[tbh]
\includegraphics[width=16.5cm]{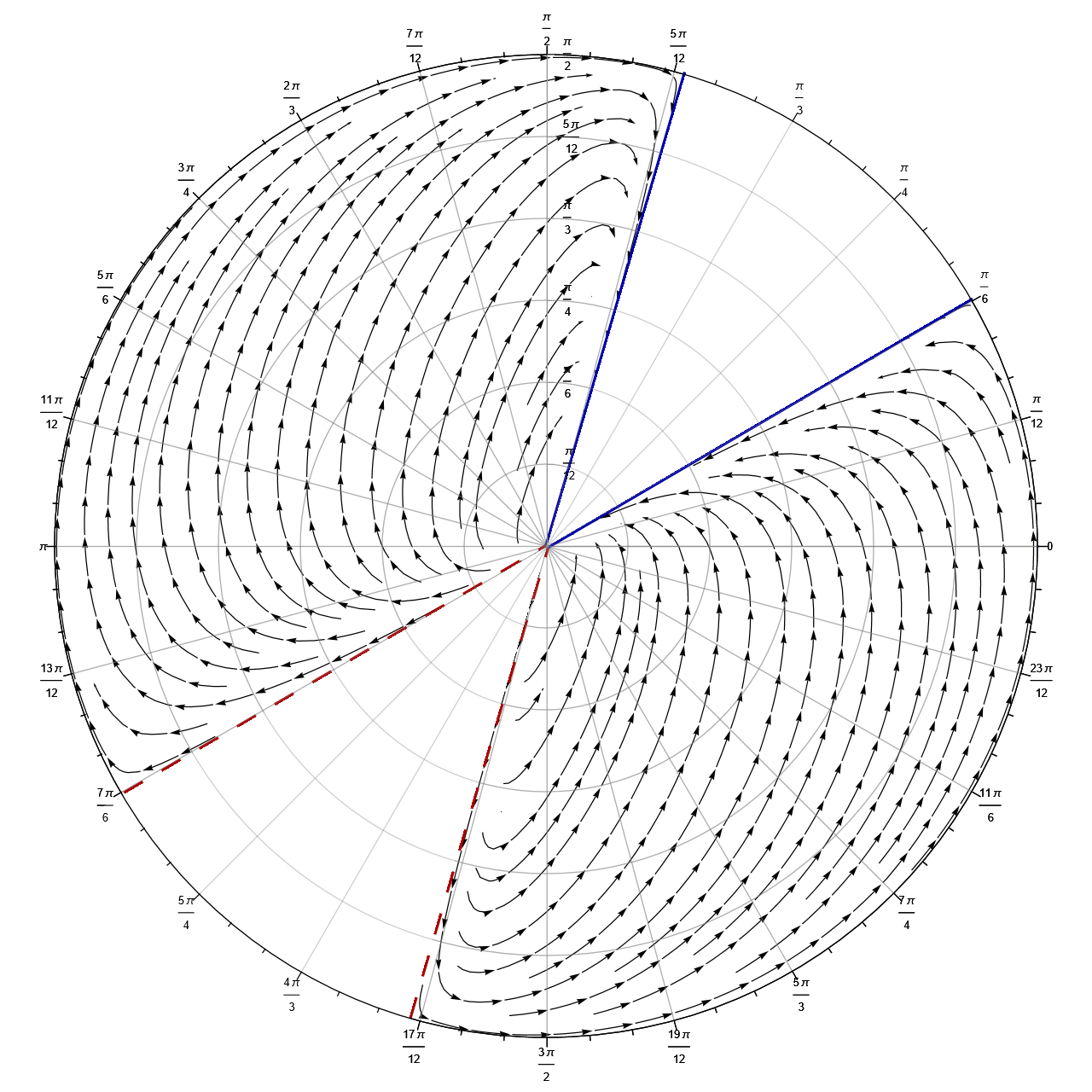}
\caption{Phase diagram for single fluid in Branch 3 for the case $\epsilon<-1$ and $w<1$. We have set $\epsilon=-2$ and $w=0$.}
\label{B3SF-2b}
\end{figure}

\begin{figure}[tbh]
\includegraphics[width=16.5cm]{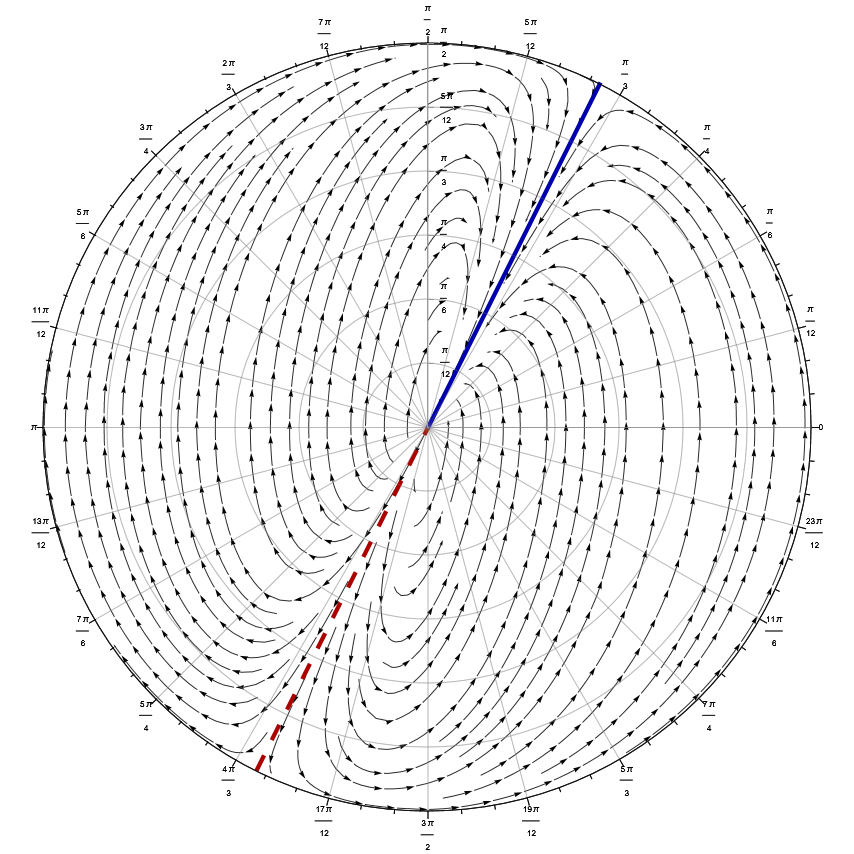}
\caption{Phase diagram for single fluid in Branch 3 for the case $-1<\epsilon<0$ and $w>1$. We have set $\epsilon=-1/2$ and $w=2$. }
\label{B3SF-05a}
\end{figure}

\begin{figure}[tbh]
\includegraphics[width=16.5cm]{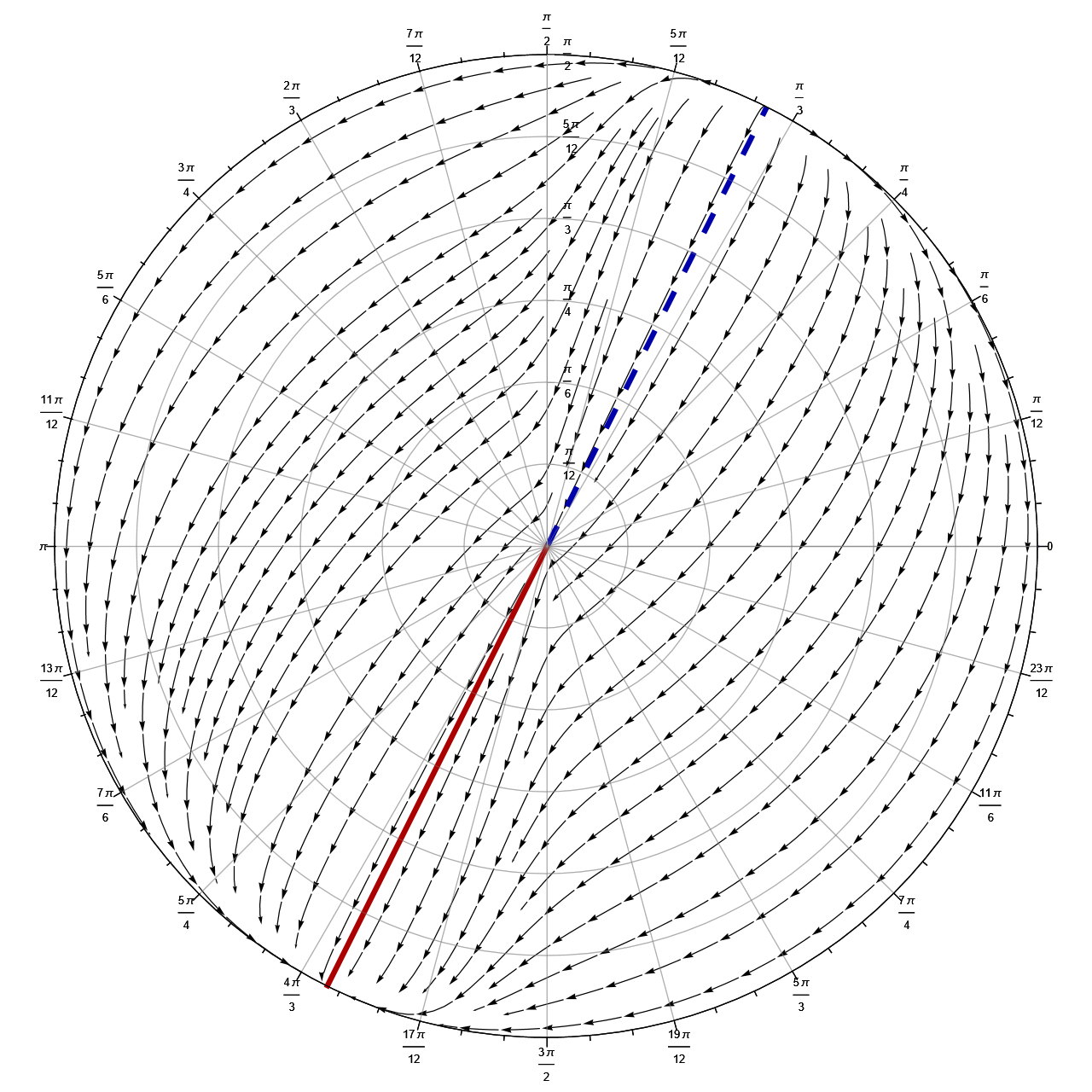}
\caption{Phase diagram for single fluid in Branch 3 for the case $-1<\epsilon<0$ and $w<1$. We have set $\epsilon=-1/2$ and $w=0$.}
\label{B3SF-05b}
\end{figure}

\begin{figure}[tbh]
\includegraphics[width=16.5cm]{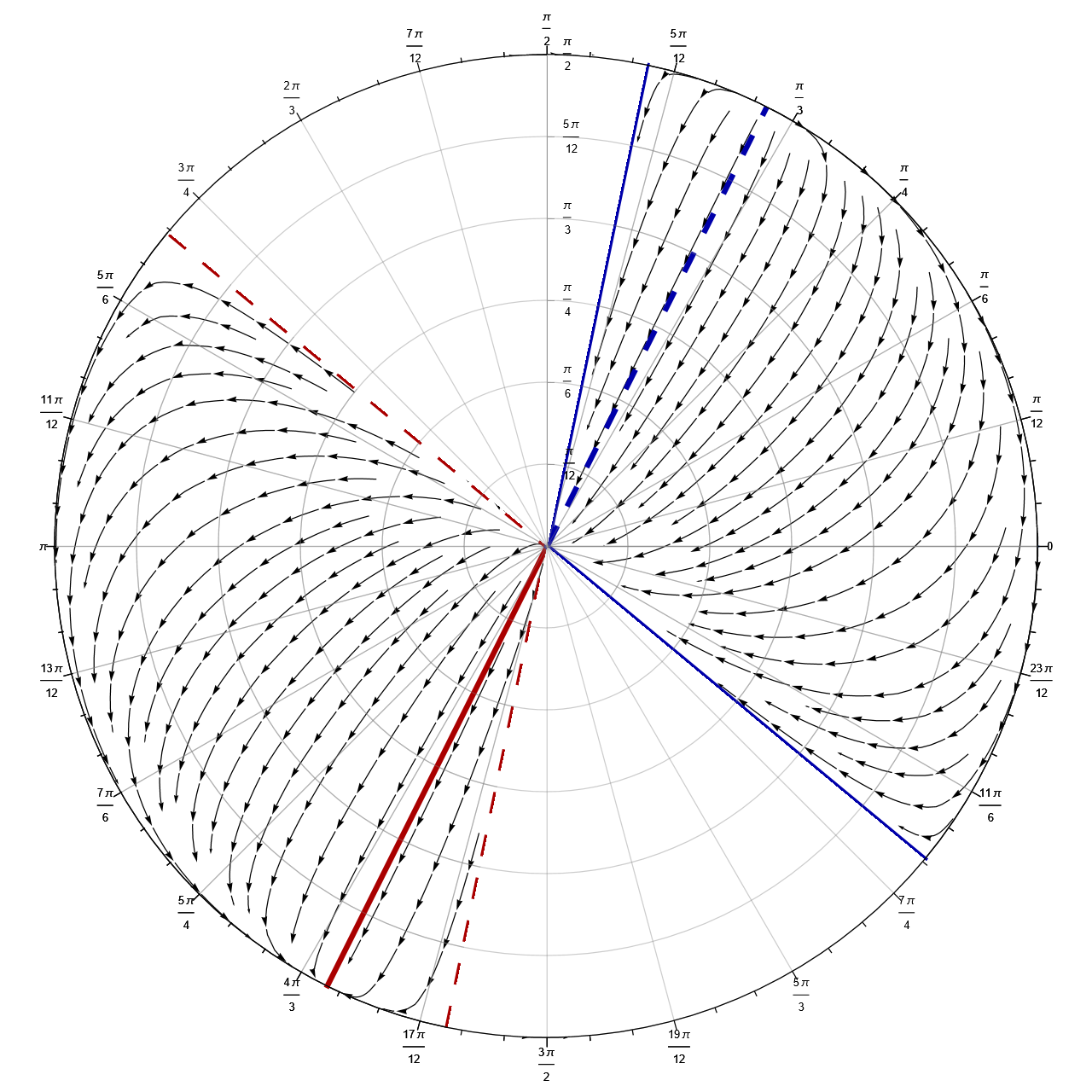}
\caption{Phase diagram for single fluid in Branch 3 for the case $\epsilon>0$ and $w>1$. We have set $\epsilon=1$ and $w=2$. }
\label{B3SF1a}
\end{figure}

\begin{figure}[tbh]
\includegraphics[width=16.5cm]{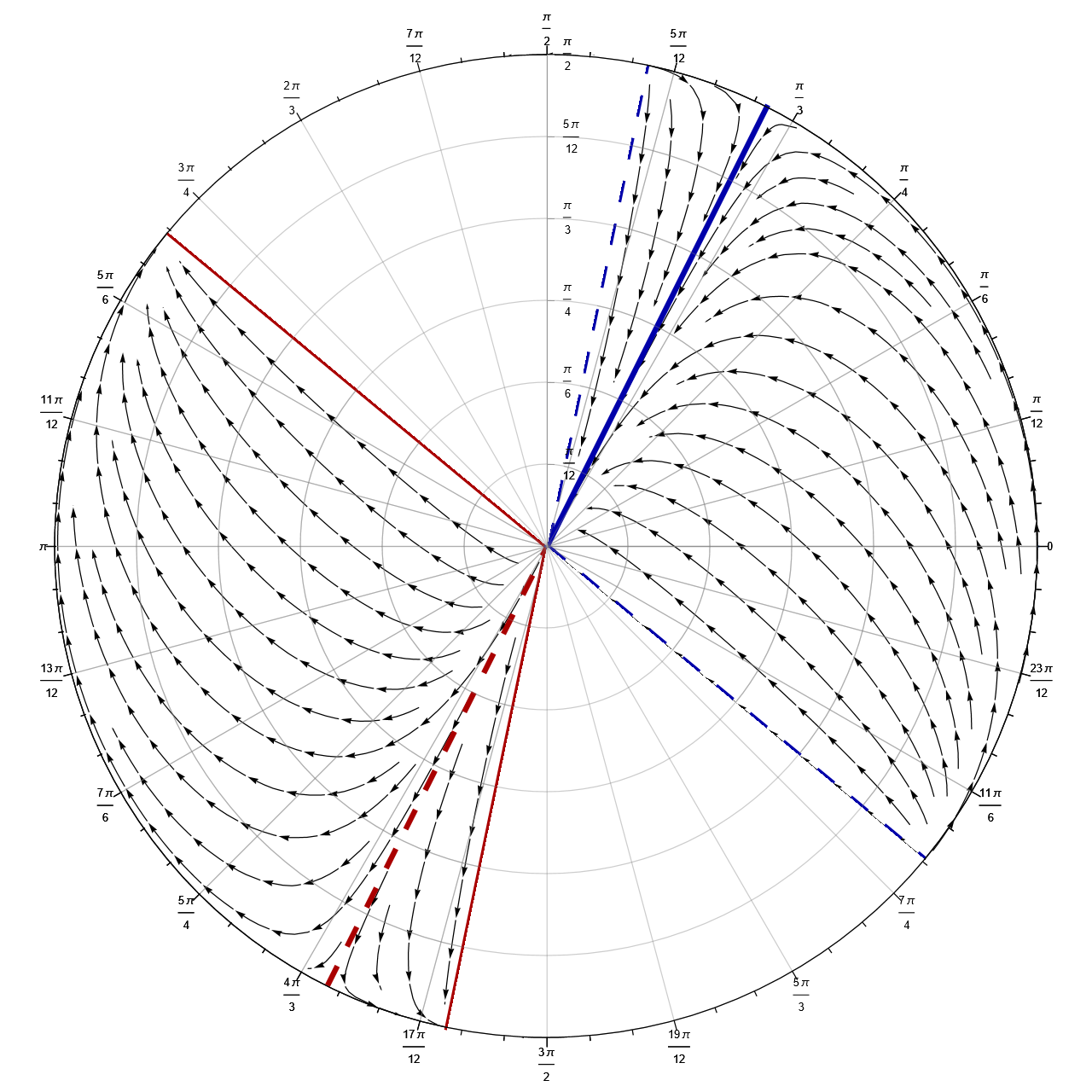}
\caption{Phase diagram for single fluid in Branch 3 for the case $\epsilon>0$ and $w<1$. We have set $\epsilon=1$ and $w=0$.}
\label{B3SF1b}
\end{figure}

We contionue our analysis with the angular fixed points. Here we find the following solutions:
\begin{enumerate}
\item
For $w=1$, all points of the phase space are angular fixed points with vanishing eigenvalues. The effective barotropic index is $w_{\lambda}=1$ which describes stiff fluid. The system for $w=1$ is described by
\begin{equation}
\dot{H}= -3 H^2,\quad\dot{K}= -3 H K
\end{equation}
\item
Another angular fixed point is given by
\begin{equation}
\label{b3sf1}
K = 2 H,
\end{equation}
with energy density
\begin{equation}
\rho=\frac{3 H^2 (\epsilon +1)}{\kappa ^2},
\end{equation}
which implies the constraint $\epsilon\ge-1$. The system reduces to
\begin{equation}
\dot{H}= -\frac{3}{2}(w+1) H^2,\quad\dot{K}= -3(w+1) H^2
\end{equation}
The Jacobi matrix takes the form
\begin{equation}
 J=
\left(
\begin{array}{cc}
 \frac{6}{5} (w-1) H & -\frac{3}{5}  (w-1)H \\
- \frac{3}{5} (w-1) H  & \frac{3}{10} (w-1)H\\
\end{array}
\right),
\end{equation}
with eigenvalues $\{\frac{3}{2} (w-1)H, 0\}$. Thus, it is an attractor for $H>0$ and $w<1$ or $H<0$ and $w>1$ while it is a repeller for $H>0$ and $w>1$ or $H<0$ and $w<1$. The effective barotropic index at this point is $w_{\lambda}=w$ and thus, the effective behavior does not deviate from the effect of the single fluid.
\item
Finally, we identify the angular fixed points
\begin{equation}
\label{b3sf2}
K = \frac{2 H }{\epsilon}\left( \epsilon \pm \sqrt{\epsilon (\epsilon + 1)} \right),
\end{equation}
which only exist for \(\epsilon>0\) or \(\epsilon<-1\), and show vanishing energy density $\rho=0$. The system takes the form
\begin{equation}
\dot{H}=\frac{3}{2} H^2 (w (\epsilon -1)-\epsilon -1),\quad\dot{K}= 3 H^2 \left(w (\epsilon -1)-\epsilon \mp2 \sqrt{\epsilon +1}-1\right)
\end{equation}The Jacobi matrix is given by
\begin{equation}
 J=
\left(
\begin{array}{cc}
 \frac{12  (w-1)H}{\epsilon  \left(2 \left(\sqrt{\frac{1}{\epsilon }+1}-1\right) \epsilon -1\right)-4} & \frac{6 (w-1) \epsilon  \left(4 \sqrt{\frac{1}{\epsilon }+1}+17 \epsilon  \left(\sqrt{\frac{1}{\epsilon }+1}+1\right)+12\right)H}{\left(\epsilon  \left(8 \sqrt{\frac{1}{\epsilon }+1}+9\right)+4\right)^2} \\
 \frac{6 (w-1) \left(\sqrt{\frac{1}{\epsilon }+1}+1\right) \epsilon H}{\epsilon  \left(8 \sqrt{\frac{1}{\epsilon }+1}+9\right)+4} & -\frac{3 (w-1) \epsilon H}{\epsilon  \left(8 \sqrt{\frac{1}{\epsilon }+1}+9\right)+4} \\
\end{array}
\right)
\end{equation}
with eigenvalues $\{0,-3 (w-1)H\}$. Thus, it is an attractor for $H>0$ and $w>1$ or $H<0$ and $w<1$, while it is a repeller for $H<0$ and $w>1$ or $H>0$ and $w<1$. The effective barotropic index is $w_{\lambda}=1$ which corresponds to stiff fluid.\\
\end{enumerate}
In Table \ref{tableb3sfa}, we summarize the angular fixed points for the third branch in the case of single fluid. The method we adopt in order to construct the phase diagrams is similar to the one applied in the case of single fluid model of the second branch. The dynamics depends on the parameter $w$ and we have to consider two cases, one with $w>1$ and one with $w<1$. We also identify three ranges of the parameter $\epsilon$ that have different effect on the dynamics.
\begin{enumerate}
\setlength{\itemsep}{0pt}
	\setlength{\parskip}{0pt}
	\setlength{\parsep}{0pt}
\item We consider the case $\epsilon<-1$ which is represented by $\epsilon=-2$ in Figures \ref{B3SF-2a} and \ref{B3SF-2b}. We find the angular fixed point \eqref{b3sf1} whose location is independent of the parameter $\epsilon$. We find a bounce for $w>1$ or a turnaround for $w<1$.
\item We also focus on the case $-1<\epsilon<0$ which is represented by $\epsilon=-1/2$ in Figures \ref{B3SF-05a} and \ref{B3SF-05b}. In this case, we identify the angular fixed points \eqref{b3sf2} whose location depends of $\epsilon$. There is a turnaround for $w>1$ or a bounce for $w<1$.
\item Another interesting case is $\epsilon>0$ which is represented by $\epsilon=1$ in Figures \ref{B3SF1a} and \ref{B3SF1b}. We identify both angular fixed points \eqref{b3sf1} and  \eqref{b3sf2}.
\end{enumerate}

\begin{table}[h!]
	\centering
	\begin{adjustbox}{width=\textwidth}
		\begin{tabular}{|c|c|c|c|}
			\hline
			$w, \epsilon$ & Angular fixed points & Behavior & Effective barotropic index \\
			\hline

			\makecell{$w=1$}
			& \makecell{all points}
			& \makecell{Saddle point}
			& \makecell{$w_{\lambda}=1$} \\
			\hline

			\makecell{$\epsilon\geq-1$}
			& \makecell{$K=2H$}
			& \makecell{Attractor for $H>0, w<1$ or $H<0, w>1$,\\
				repeller for $H>0, w>1$ or $H<0, w<1$}
			& \makecell{$w_{\lambda}=-1$} \\
			\hline

			\makecell{$\epsilon>0$ or $\epsilon<-1$}
			& \makecell{$K=\frac{2H}{\epsilon}(\epsilon\pm\sqrt{\epsilon(\epsilon+1)})$}
			& \makecell{Attractor for $H>0, w>1$ or $H<0, w<1$,\\
				repeller for $H>0, w<1$ or $H<0, w>1$}
			& \makecell{$w_{\lambda}=1$} \\
			\hline
		\end{tabular}
	\end{adjustbox}
	\caption{Angular fixed points in the case of single fluid for Branch 3.}
	\label{tableb3sfa}
\end{table}

\subsubsection{Dust and Radiation}
Substituting \eqref{rho3} and \eqref{drho3} into the continuity equation \eqref{CE2}, we obtain an expression that involves only the variables $H,K,X$ and their derivatives. Combining with \eqref{B3}, the dynamical system takes the form
\begin{subequations}
\begin{align}
\dot{H}&=\frac{-4 H^2 (X+6 \epsilon +3)-4 H K (X-3) \epsilon +K^2 (X-3) \epsilon }{8 (\epsilon +1)}, \\
\dot{K}&=\frac{-4 H^2 (X-3)-4 H K (X \epsilon +3)+K^2 (X-3) \epsilon }{4 (\epsilon +1)}, \\
\dot{X}&= H (X-1) X.
\end{align}
\end{subequations}
Again, as in Branch 2, we find an integrable system, and note that there exists a 0-homogeneous function
\begin{equation}
Y(H,K,X)=\ln \left(\frac{2 H ((\epsilon+4) H+4 \epsilon K)}{H^2+K^2}-2 \epsilon\right)-2 \ln \left(\frac{2 H-K}{\sqrt{H^2+K^2}}\right)-2 \ln (1-x)+3 \ln x\,,
\end{equation}
which is constant along the trajectories, \(\dot{Y} = 0\), and can thus help to identify angular trajectories later.

The occurrence of bounces or turnarounds is determined by the expression of $\dot{H}$ at $H=0$ given by
\begin{equation}
\dot{H}=\frac{\epsilon (X-3)K^2   }{8 (\epsilon +1)}.
\end{equation}
If we consider the condition $\rho\ge 0$ as well, we find that a bounce occurs for $-1<\epsilon<0$ or a turnaround for $\epsilon<-1$.

The effective barotropic index for this system takes the following form
\begin{equation}
w_{\lambda}=\frac{1}{3} \left(\frac{(X-3) (K-2 H)^2}{K (\epsilon +1) (4 H-K)}+X\right).
\end{equation}
Therefore at a bounce or turnaround point, it reduces to
\begin{equation}
w_{\lambda}=\frac{X \epsilon +3}{3 \epsilon +3}.
\end{equation}

Further, there is only one fixed point
\begin{equation}
H=K=0,
\end{equation}
with vanishing eigenvalues.

\begin{figure}[h]
\includegraphics[width=16.5cm]{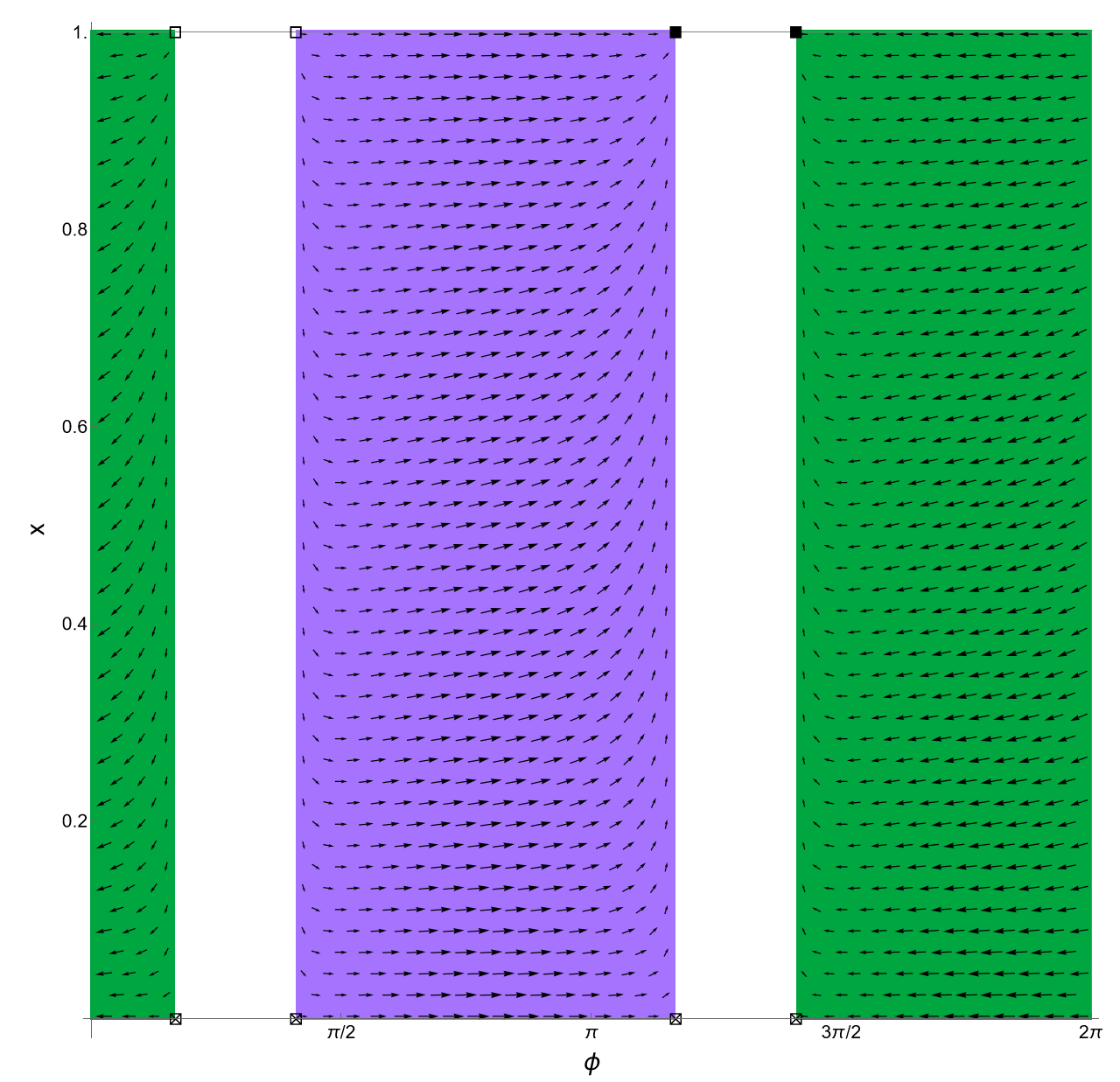}
\caption{Phase diagram for dust and radiation in Branch 3 for the case $\epsilon=-2$. }
\label{B3E-2}
\end{figure}

\begin{figure}[h]
\includegraphics[width=16.5cm]{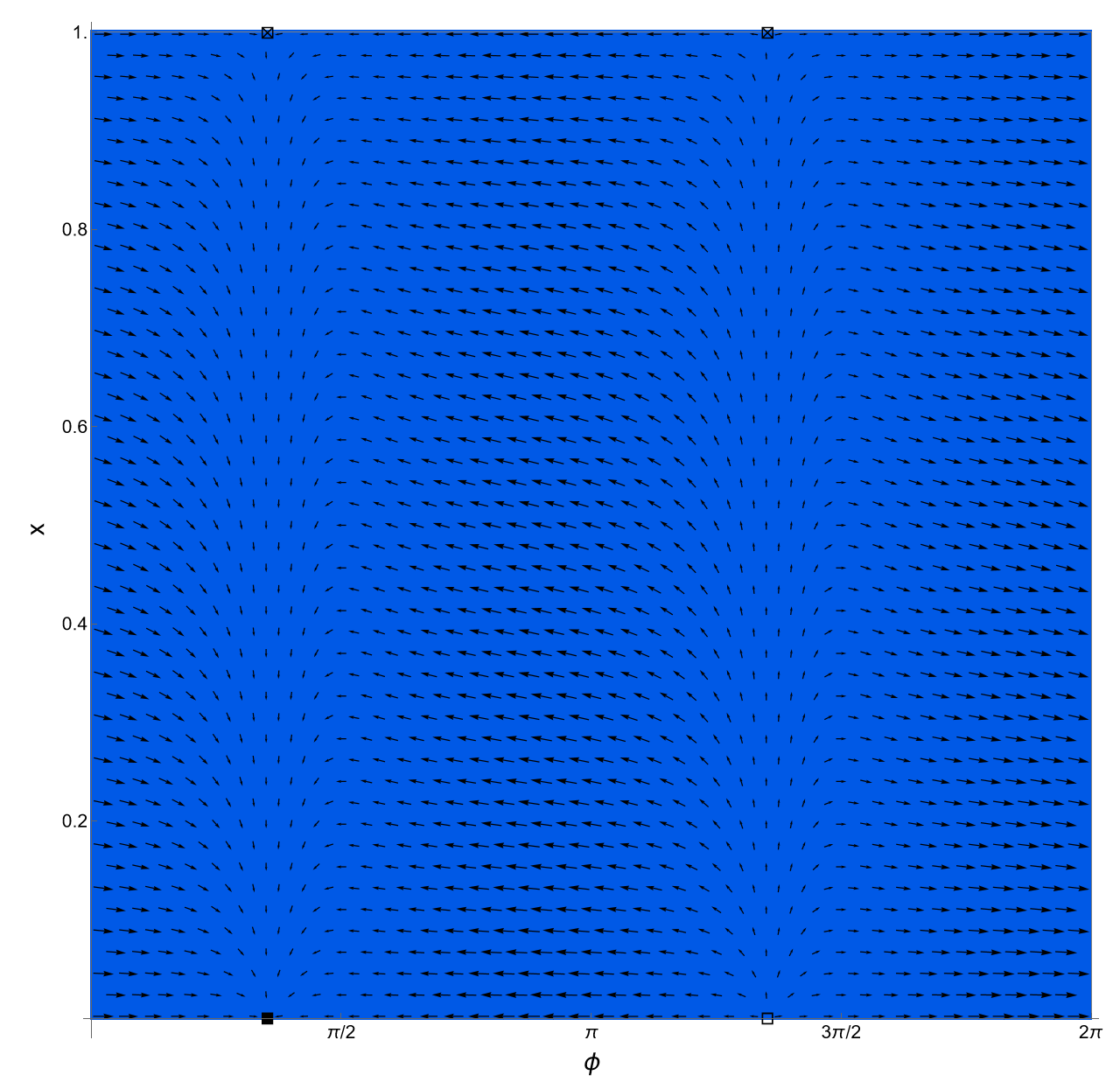} \caption{Phase diagram for dust and radiation in Branch 3 for the case $\epsilon=-1/2$. } \label{B3E-05}
\end{figure}

\begin{figure}[h]
\includegraphics[width=16.5cm]{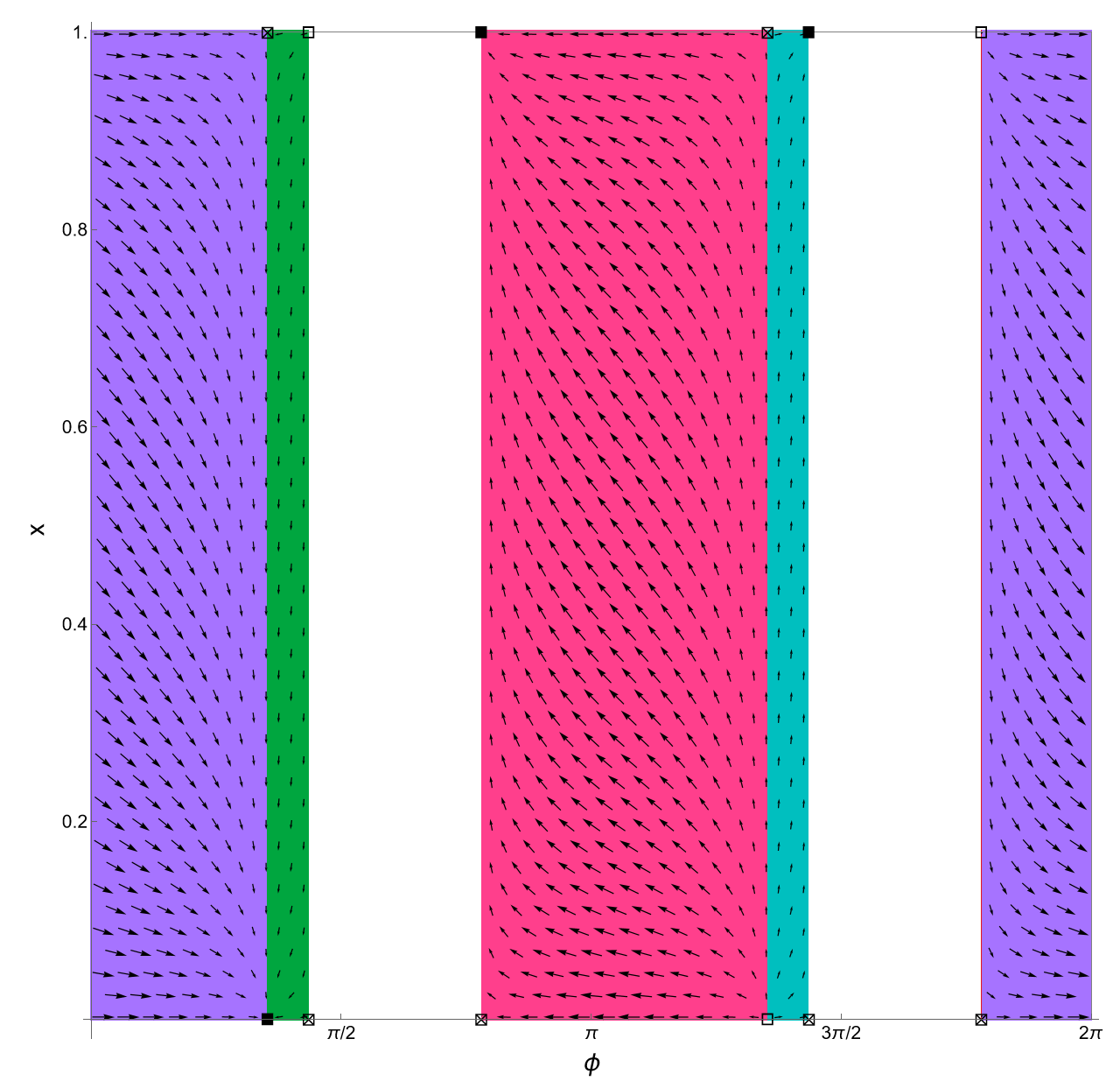}
\caption{Phase diagram for dust and radiation in Branch 3 for the case $\epsilon=1$. }
\label{B3E1}
\end{figure}

We then determine the angular fixed points, which yields the following results:
\begin{enumerate}
\item
The unique fixed point $H=K=0$ found previously is also an angular fixed point.
\item
We also find the angular fixed point
\begin{equation}
\label{B3AF1}
K=2H,\quad X=0,
\end{equation}
with energy density
\begin{equation}
\rho=\frac{3 H^2 (\epsilon +1)}{\kappa ^2},
\end{equation}
which implies the constraint $\epsilon>-1$. The dynamical system reduces to
\begin{equation}
\dot{H}= -\frac{3}{2} H^2\,,\quad \dot{K}= -3 H^2
\end{equation}
The Jacobi matrix takes the form
\begin{equation}
J=\left(
\begin{array}{ccc}
 -\frac{6}{5H}  & \frac{3 }{25 H} & 0 \\
 \frac{3 }{25 H} & -\frac{3 }{50 H}  & 0 \\
 0 & 0 & -\frac{H}{\sqrt{5} |H|} \\
\end{array}
\right),
\end{equation}
with eigenvalues $\left\{0,-\frac{H}{\sqrt{5} |H|},-\frac{3}{10 H}\right\}$. Thus, it is an attractor for $H>0$ or a repeller for $H<0$. The effective barotropic index is $w_{\lambda}=0$ which represents dust.\\
\item
We have the point
\begin{equation}
\label{B3AF2}
K=2H,\quad X=1,
\end{equation}
with energy density
\begin{equation}
\rho=\frac{3 H^2 (\epsilon +1)}{\kappa ^2},
\end{equation}
which implies the constraint $\epsilon>-1$. The dynamical system takes the form
\begin{equation}
\dot{H}= -6 H^2,\quad \dot{K}= -4 H^2.
\end{equation}
The Jacobi matrix is
\begin{equation}
J=\left(
\begin{array}{ccc}
 -\frac{4 }{25H}  & \frac{2 }{25H} & 0 \\
 \frac{2 }{25H} & -\frac{1}{25H} & 0 \\
 0 & 0 & \frac{H}{\sqrt{5} |H|} \\
\end{array}
\right),
\end{equation}
with eigenvalues $\left\{0,\frac{H}{\sqrt{5} |H|},-\frac{1}{5 H}\right\}$. Thus, it is a saddle point. The effective barotropic index is $w_{\lambda}=1/3$ and thus, it corresponds to radiation.\\
\item
We also identify the point
\begin{equation}
\label{B3AF3}
K=2H\left(1\pm\sqrt{\frac{1+\epsilon}{\epsilon}}\right), \quad X=0,
\end{equation}
whose existence requires the conditions \(\epsilon<-1\) or \(\epsilon>0\), and where we have vanishing energy density $\rho=0$. The dynamical system reduces to
\begin{equation}
\dot{H}= -3 H^2,\quad \dot{K}= 6 H^2 \left(\mp\sqrt{\frac{1}{\epsilon }+1}-1\right).
\end{equation}
The Jacobi matrix reads
\begin{equation}
J=\left(
\begin{array}{ccc}
 \frac{12 \epsilon }{H \left(2 \left(\sqrt{\frac{1}{\epsilon }+1}+1\right) \epsilon ^3+\epsilon ^2+\left(40-32 \sqrt{\frac{1}{\epsilon }+1}\right) \epsilon +16\right)}&-\frac{6 \epsilon ^2 \left(17 \epsilon  \left(\sqrt{\frac{1}{\epsilon }+1}-1\right)+4 \sqrt{\frac{1}{\epsilon }+1}-12\right)}{H \left(\left(8 \sqrt{\frac{1}{\epsilon }+1}-9\right) \epsilon -4\right)^3} & 0 \\
\frac{6 \left(\sqrt{\frac{1}{\epsilon }+1}-1\right) \epsilon ^2}{H \left(\epsilon  \left(9-8 \sqrt{\frac{1}{\epsilon }+1}\right)+4\right)^2}& \frac{3 \epsilon ^2}{H \left(\epsilon  \left(9-8 \sqrt{\frac{1}{\epsilon }+1}\right)+4\right)^2} & 0\\
0 & 0 & -\frac{H}{|H|\sqrt{ \left(-8 \sqrt{\frac{1}{\epsilon }+1}+\frac{4}{\epsilon }+9\right)}}
\end{array}
\right)
\end{equation}
with eigenvalues $\left\{0,-\frac{H}{|H|\sqrt{\frac{ \left(\epsilon  \left(8 \sqrt{\frac{1}{\epsilon }+1}+9\right)+4\right)}{\epsilon }}},\frac{3 \epsilon }{H \left(\epsilon  \left(8 \sqrt{\frac{1}{\epsilon }+1}+9\right)+4\right)}\right\}$. Thus, it is a saddle point. The effective barotropic index is $w_{\lambda}=1 $ and thus, it describes a stiff fluid.
\item
Finally, we find the angular fixed point
\begin{equation}
\label{B3AF4}
K=2H\left(1\pm\sqrt{\frac{1+\epsilon}{\epsilon}}\right), \quad X=1,
\end{equation}
which likewise requires \(\epsilon<-1\) or \(\epsilon>0\) and is accompanied by vanishing energy density $\rho=0$. The dynamical system takes the form
\begin{equation}
\dot{H}= -3 H^2, \quad \dot{K}= 6 H^2 \left(\mp\sqrt{\frac{1}{\epsilon }+1}-1\right).
\end{equation}
The Jacobi matrix is
\begin{equation}
J=\left(
\begin{array}{ccc}
\frac{8 \epsilon  \left(\epsilon  \left(16 \sqrt{\frac{1}{\epsilon }+1}+34 \epsilon  \left(\sqrt{\frac{1}{\epsilon }+1}+1\right)+33\right)+4\right)}{H \left(\epsilon  \left(8 \sqrt{\frac{1}{\epsilon }+1}+9\right)+4\right)^3} & -\frac{4 \epsilon ^2 \left(4 \sqrt{\frac{1}{\epsilon }+1}+17 \epsilon  \left(\sqrt{\frac{1}{\epsilon }+1}+1\right)+12\right)}{H \left(\epsilon  \left(8 \sqrt{\frac{1}{\epsilon }+1}+9\right)+4\right)^3} & 0 \\
 -\frac{4 \left(\sqrt{\frac{1}{\epsilon }+1}+1\right) \epsilon ^2}{H \left(\epsilon  \left(8 \sqrt{\frac{1}{\epsilon }+1}+9\right)+4\right)^2} & \frac{2 \epsilon ^2}{H \left(\epsilon  \left(8 \sqrt{\frac{1}{\epsilon }+1}+9\right)+4\right)^2} & 0 \\
 0 & 0 & \frac{H}{|H|\sqrt{ \left(4 \left(\sqrt{\frac{1}{\epsilon }+1}+1\right)^2+1\right)}}
\end{array}
\right)
\end{equation}
with eigenvalues $\left\{0,\frac{H}{|H|\sqrt{\frac{ \left(\epsilon  \left(8 \sqrt{\frac{1}{\epsilon }+1}+9\right)+4\right)}{\epsilon }}},\frac{2 \epsilon }{H \left(\epsilon  \left(8 \sqrt{\frac{1}{\epsilon }+1}+9\right)+4\right)}\right\}$. Thus, it is a repeller for $H>0$ or an attractor for $H<0$. The effective barotropic index for this point is $w_{\lambda}=1 $ which represents a stiff fluid.
\end{enumerate}

\begin{table}[h!]
\centering
\resizebox{1\textwidth}{!}{
\begin{tabular}{|c|c|c|c|} \hline
$\epsilon, w$ & Angular fixed points & Behavior & Effective barotropic index \\ \hline
 $\epsilon, w  \in \mathbb{R}$ & $H=K=0$ & Trivial & -\\ \hline
 $\epsilon > -1$  & $K=2H, \; X=0$ & Attractor for $H>0$, repeller for $H<0$ & $w_{\lambda}=0$ \\ \hline
$\epsilon> -1 $& $K=2H, \; X=1$  & Saddle point  & $w_{\lambda}=1/3$ \\ \hline
$\epsilon<-1$ or $\epsilon>0$ &$K=2H\left(1\pm\sqrt{\frac{1+\epsilon}{\epsilon}}\right), \; X=0$ & Saddle point  & $w_{\lambda}=1$\\ \hline
$\epsilon<-1$ or $\epsilon>0$ &$K=2H\left(1\pm\sqrt{\frac{1+\epsilon}{\epsilon}}\right), \;X=1$ & Attractor for $H < 0$, repeller for $H > 0$ & $w_{\lambda}=1$ \\ \hline
\end{tabular} }
\caption{Angular fixed points in the case of dust and radiation for Branch 3.}
\label{tableb3mra}
\end{table}

In Table \ref{tableb3mra}, we summarize the angular fixed points and their behavior for the system of Branch 3 in the case of dust and radiation. In order to construct the phase diagrams, we follow the method discussed for the same model in Branch 2. We identify three ranges of the parameter $\epsilon$ that have different effect on the dynamics and we provide a representative phase diagram for each case.

\begin{enumerate}
\item We consider the case $\epsilon<-1$ which is represented by $\epsilon=-2$ in Figure \ref{B3E-2}. We identify the angular fixed points \eqref{B3AF3} and \eqref{B3AF4} whose location depends on the value of $\epsilon$. For this range of the parameter $\epsilon$ only a turnaround is possible.

\item We study the case $-1<\epsilon<0$ which is represented by $\epsilon=-1/2$ in Figure \ref{B3E-05}. We find the points \eqref{B3AF1} and \eqref{B3AF2} whose location does not depend on $\epsilon$. In this case, a bounce occurs.

\item The last case is $\epsilon>3$ which is represented by $\epsilon=1$ in Figure \ref{B3E1}. This case includes all the angular fixed points previously discussed while no bounces or turnarounds occur.
\end{enumerate}

\section{Conclusion}
\label{sec:conclusion}
In this paper, we studied the cosmological dynamics of Newer General Relativity, a symmetric teleparallel theory, applying the dynamical systems approach in a Friedmann–Lemaître–Robertson–Walker universe with matter. In total, there are four branches of cosmological equations and we focused on the three flat branches. We considered two matter models: one that consists of a single fluid and one with dust and radiation. In a previous work, the full parameter Newer General Relativity was studied in vacuum \cite{Hohmann:2025kxp}. The inclusion of matter leads to more complicated dynamical systems and the analysis of the full parameter theory becomes challenging. For this reason, we focused on a physically motivated subclass, the Type 1 Newer GR, a one-parameter theory which satisfies the post-Newtonian limit.

For each matter model, we systematically studied the cosmological dynamics for each flat branch. We found that the first branch reduces to the GR dynamics. In order to solve the system for the reamining branches 2 and 3, we had to eliminate the constraint equations. For both branches, we investigated the possibility of finite time singularities and we showed that in the second branch a sudden singularity occurs at $H=-K(\epsilon+3)/4$ while for the third branch no singularities appear. We also explored the occurrence of bounces or turnarounds and we found that it depends on the values of parameters $\epsilon$ as well as $w$ in the case of single fluid. In particular, bounces or turnarounds occur for $\epsilon>0$ in the second branch and for $\epsilon<0$ in the third branch. In the case of the second branch with single fluid, a bounce followed by \(H \to 0\) occurs for $w<1/9$. In the case of dust and radiation, we identify similar behavior for $X<1/3$. For the third branch with single fluid, we notice that bounces followed by \(H \to 0\) occur for $\epsilon<-1$ and $w>1$ as well as for $-1<\epsilon<0$ and $w<1$. The case with dust and radiation indicates that there is a bounce followed by \(H \to 0\) for $-1<\epsilon<0$. Additionally, we identified the (angular) fixed points and we investigated their stability by computing the eigenvalues of their Jacobi matrices. We concluded that all systems include attractors, repellers and saddles whose existence and location might depend on the parameters $\epsilon$ as well as $w$ in the case of single fluid. We also discussed the emergence of phantom dark energy behavior, which again depends on the parameter values. Finally, for better understanding and visualizing the results of our analysis, we provided phase diagrams for all the possible qualitatively different cases.

We emphasize that this analysis implies richer cosmological dynamics in comparison to the trivial vacuum case. We also notice that the beyond-GR branches do not admit a Big Bang singularity. They might undergo a phase of expansion followed by a turnaround and then a phase of contraction or vice versa for a bounce occurrence. Finally, we mention that we investigated the possibility of trajectories exhibiting successive phases of acceleration, deceleration and acceleration that could potentially mimic the $\Lambda$CDM model. However, we did not identify any trajectories with this type of evolution.

We leave the analysis of Type 2 Newer GR for future work, since the corresponding cosmological system requires a different approach to solve it. As a further extension, one could also consider a more general analysis of the full parameter space of Newer General Relativity with matter by applying more advanced methods. Finally, it would be interesting to explore cosmological perturbations by applying the methods discussed in \cite{Heisenberg:2023wgk,Heisenberg:2023tho}.

\begin{acknowledgments}
The authors gratefully acknowledge the full financial support by the Estonian Research Council through the Personal Research Funding project PRG2608 and the Center of Excellence TK202 ``Fundamental Universe''.
\end{acknowledgments}

\bibliography{nmdynsys}

\end{document}